\documentclass[11pt]{article}
\usepackage[margin=1.0in]{geometry}
\usepackage{setspace}
\usepackage{amsmath,amssymb,graphicx}
\usepackage[pagebackref=true]{hyperref}
\usepackage{slashed}
\usepackage[scr=boondox]{mathalpha}
\usepackage{mleftright}
\mleftright

\usepackage[T1]{fontenc}

\usepackage[utf8]{inputenc}

\usepackage[greek,english]{babel}

\usepackage{framed}

\numberwithin{equation}{section}
\usepackage[font=small,labelfont=bf]{caption}
\usepackage{cite}
\usepackage{comment}

\usepackage{slashed}

\newcommand{\iu}{{\mathrm i}}
\newcommand{\E}{{\mathrm e}}

\newcommand{\RR}{{\mathbb{R}}}
\newcommand{\ZZ}{{\mathbb{Z}}}

\newcommand{\rmd}{\textrm{d}}

\DeclareMathOperator{\sgn}{sgn}

\newcommand{\be}{\begin{equation}}
\newcommand{\ee}{\end{equation}}

\usepackage{xcolor}
\usepackage{bm}

\title{\bf  Extremality Horizons and the \\Boundaries of Complex Moduli Space}
\author{Muldrow Etheredge${}^1$, Ben Heidenreich${}^2$, Matthew Reece${}^3$, and Tom Rudelius${}^4$\\[0.25em]
{\small \color{gray} \texttt{muldrow.etheredge@mpp.mpg.de},~\texttt{bheidenreich@umass.edu},}\\[0.25em] {\small \color{gray} \texttt{mreece@g.harvard.edu},~\texttt{thomas.w.rudelius@durham.ac.uk}}\\[0.25em]
{\small${}^1$ Max-Planck-Institut f\"ur Physik (Werner-Heisenberg-Institut), Garching, 85748, GER}\\[0.25em]
{\small${}^2$ Department of Physics, University of Massachusetts, Amherst, MA 01003 USA}\\[0.25em]
{\small${}^3$ Leinweber Institute for Theoretical Physics at Harvard and }\\ 
{\small Department of Physics, Harvard University, Cambridge, MA 02138 USA}\\[0.25em]
{\small${}^4$ Department of Mathematical Sciences, Durham University, Durham, DH1 3LE, UK}
}

\begin{document}
\maketitle

\begin{abstract}
We derive extremal gravitational instanton solutions for theories of coupled axions, moduli, and gravity through the gradient flow of a scalar function. This scalar function, evaluated on the asymptotic field values, is equal to the classical action evaluated on the instanton solution (up to a boundary term in the instanton core). Using this result, we show that for axion theories obtained by compactifying a gauge theory on a circle, there are classical extremal instanton solutions whose action matches that expected from wrapping the worldline of an extremal charged black hole on the circle. Such extremal instanton solutions have zero action along a null surface in complexified field space, which we call the extremality horizon. An infinite tower of extremal black holes also becomes massless at the extremality horizon, signaling a breakdown of local quantum field theory. In examples, we find that the extremality horizon and the null surface associated with decompactification bound the region of complexified field space in which local quantum field theory is valid. This motivates a natural conjecture, generalizing the Distance Conjecture, that local quantum field theory must break down at or before points in complexified field space which are connected to infinite-distance boundaries of the real field space by null geodesics. 
\end{abstract}

\clearpage
\tableofcontents
\clearpage
\section{Introduction}

Classical solutions in gravitational theories often carry clues about the nature of quantum gravity. Black hole and wormhole solutions, in particular, lie at the heart of many of the puzzles of quantum gravity and their proposed solutions. In this paper we focus on another class of solutions: extremal instantons, which have a perfectly flat Euclidean metric but nontrivial profiles for scalar fields. We describe a simple procedure for finding these solutions, and comment on their possible relation to the Weak Gravity Conjecture and to the broader question of when complexified solutions to classical gravity should be included as saddles in the quantum gravitational path integral. 

The Euclidean extremal instanton solutions that we study may be thought of as carrying a charge under an axion (periodic scalar) field, or equivalently a magnetic charge under a $(D-2)$-form gauge field. The analytic continuation to Euclidean signature requires that the axion field take imaginary values, so these solutions lie in a complexification of the ordinary scalar field space. Extremal instantons are a marginal case between two other classes of solutions: axion wormholes (with two asymptotic boundaries) and cored instantons (which, like extremal instantons, are one-sided, but which have divergent spacetime curvature in their core)~\cite{Giddings:1987cg, Giddings:1988cx, Lee:1988ge, Abbott:1989jw, Coleman:1989zu, Kallosh:1995hi, Gutperle:2002km, Bergshoeff:2004pg, Bergshoeff:2004fq, Arkani-Hamed:2007cpn}. These solutions are of interest for many reasons. For one, axion fields play a major role in particle physics, and Euclidean gravitational instantons may contribute to their effective potential. For another, dimensional reduction of an ordinary gauge field can give rise to an axion field, in which case the instanton and wormhole solutions in the axion theory may shed light on the higher-dimensional gauge theory.

In this paper, we show that an adaptation of the ``fake superpotential'' or Hamilton-Jacobi formalism that is widely used to study extremal charged black holes~\cite{Ceresole:2007wx,Andrianopoli:2007gt,Andrianopoli:2009je,Andrianopoli:2010bj,Trigiante:2012eb} can be used to find extremal instanton solutions. In particular, there is a scalar function $\mathcal{D}(\phi,\vartheta)$ of moduli fields $\phi$ and imaginary axions $\vartheta$ such that extremal instanton solutions may be found as gradient flows with respect to $\mathcal{D}$, and $\mathcal{D}$ evaluated on the asymptotic field data gives the action of the instanton, up to a possible boundary contribution in the instanton core; the precise statement is~\eqref{SEfull}. This formalism also allows us to demonstrate a sharp connection between extremal black holes in $D$ spacetime dimensions and extremal instantons in $d = D-1$ spacetime dimensions. An extremal black hole with moduli-dependent mass $M(\phi)$ and charge $q \in \ZZ$ under a gauge field $A$, dimensionally reduced on a circle with radion-dependent circumference $2\pi R \,\E^{\rho}$, gives rise to an extremal instanton solution with action
\begin{equation}
    S = 2\pi R\, \E^{\rho} M(\phi) - \iu q\theta,
\end{equation}
where $\theta = \oint A$ is the (asymptotic value of the) axion arising from the gauge field holonomy around the circle. This result is intuitive from the viewpoint that wrapping the extremal black hole's worldline on the compactification circle should produce an extremal instanton.\footnote{An argument for this was given in section 5.5 of~\cite{Heidenreich:2015nta}, but with a caveat about a possible contribution from $r \to 0$ that would spoil the relationship. We find that extremal instanton actions generally can have such contributions, as in~\eqref{SEfull}, but that they vanish specifically in the case of dimensional reduction, as discussed below~\eqref{eq:dSdlambdabetter}.} We will refer to the first term in this expression (i.e., the real part if $\theta$ is real), $2\pi R\, \E^{\rho} M(\phi)$, as the {\em reduced action}. In the context of axion physics, this is often simply called the action, an abuse of language that we will be careful to avoid: the full action includes the $\iu q\theta$ term, which becomes {\em real} in Euclidean solutions where $\theta$ is imaginary.

This result has an intriguing consequence: because $M(\phi) \propto |q|$, there is an infinite family of extremal instantons labeled by a charge $q \in \ZZ$ which all have $S = 0$ at the same critical value $\vartheta_* = \iu \theta_* = \pm 2\pi R\, \E^\rho M(\phi)/|q|$. We refer to the resulting collapse of the semiclassical expansion as an {\em extremal instanton catastrophe}, and to the locations in complexified field space where this occurs as {\em extremality horizons}. A corollary of our derivation of extremal instanton solutions is that the extremality horizons are surfaces ruled by null geodesics in the complexified field space.

We also consider extremal black holes in the $d$-dimensional theory. The mass of such a black hole is determined by the mass of a $D$-dimensional extremal black hole together with its momentum along the circle direction. This momentum is twisted by the axion, in the sense that it is proportional to $n - \frac{q \theta}{2\pi}$ where $n$ is the Kaluza-Klein charge, $q$ is the charge under the $D$-dimensional U(1), and $\theta$ is the asymptotic axion value. When $n = 0$, the mass takes the schematic form $m_d^2 = m_D^2 +m_\mathrm{KK}^2 \left(\frac{q\theta}{2\pi}\right)^2$. When $\theta$ is analytically continued to imaginary values, the second term becomes negative, and at some critical $\vartheta_*$ the mass of an infinite tower of $d$-dimensional extremal black holes goes to zero. We show that the extremal black hole mass factors in terms of the extremal instanton action, so this critical value $\vartheta_*$ is the {\em same} extremality horizon that we derived by studying the extremal instantons. Because an infinite tower of massive objects become massless at this boundary, we view it as a true physical boundary of field space, at which local quantum field theory breaks down.

The extremal instanton catastrophe is suggestive of a motivation for the Weak Gravity Conjecture (WGC). The WGC is the proposal that in any quantum gravity theory containing a gauge field, there must be a charged particle that is sufficiently light for an extremal charged black hole to decay~\cite{ArkaniHamed:2006dz}. While this is often stated as the condition that the particle's mass is less than its charge in Planck units, the precise quantitative bound that the WGC imposes on the charge-to-mass ratio depends on the black hole extremality bound, which in turn depends on how scalar moduli fields appear in the gauge kinetic function~\cite{Heidenreich:2015nta}.\footnote{A related conjecture postulates that self-repulsive particles should exist~\cite{ArkaniHamed:2006dz, Palti:2017elp, Heidenreich:2019zkl}. In this paper, we focus on the extremality form of the WGC.} For a detailed review of the WGC and its implications, see~\cite{Harlow:2022ich}.

Charged particles respecting the WGC (referred to as {\em superextremal} particles) give rise, under circle compactifications, to instanton effects arising from wrapped worldlines. The statement that the particle is superextremal is precisely the statement that the corresponding instanton effect becomes unsuppressed at some $|\vartheta_c| < |\vartheta_*|$, before the extremality catastrophe happens. Superextremal particles are expected to invalidate the semiclassical calculation of the extremal instanton  effects~\cite{Lin:2026ztf}, and in this sense preempt the extremal instanton catastrophe. Their own instanton effects produce a singularity in complexified field space at $\vartheta_c$, but it is a mild one, at which a single particle becomes massless. This gives a motivation for the WGC: the twin catastrophes of infinitely many extremal instantons having zero action and infinitely many extremal black holes becoming light at the extremality horizon are reached in a more gradual way if a tower of superextremal particles exists, gradually making the theory more poorly behaved near the boundary instead of having the catastrophe appear all at once. We say that this is a motivation for the WGC, not an argument for it, because we have not identified a sharp physical principle that conflicts with the catastrophe happening exactly at the extremality horizon without prior singularities. 

It is intriguing that the extremal horizons are traced out by null geodesics that end at an infinite-distance boundary of the real slice of field space. In quantum gravity, the Distance Conjecture states that local quantum field theory should break down at such infinite-distance boundaries due to the existence of an infinite tower of particles becoming massless~\cite{Ooguri:2006in} (see also~\cite{Heidenreich:2018kpg, Grimm:2018ohb, Lee:2019wij}). This general expectation is borne out by the infinite tower of extremal black holes that become light at the extremality horizon, signaling that the entire null geodesic is a physical boundary of the complexified field space. The decompactification limit from $d$ to $D$ dimensions is {\em also} a null surface in the complexified field space, which in examples we study corresponds to the Poincar\'e horizon of an AdS slice of field space (or, in one case, to the horizon of a static patch observer in a dS field space). This is again a physical boundary of the complexified field space, not just a coordinate boundary, because an infinite tower of Kaluza-Klein modes becomes massless there. These results, together with consideration of some examples in string theory, suggest that the boundaries of complexified field space swept out by null geodesics that end at infinite-distance points of the real field space mark the breakdown of local quantum field theory. In some cases this allows a stronger inference of properties of the tower than the original Distance Conjecture: for example, if the null boundary involves the imaginary axion direction, the tower of states that become light must have axion-dependent masses. It would be very interesting to explore this further and to see whether it provides a useful constraint on quantum gravity or a guide to which complex saddles should be included in gravitational path integrals. The latter question has important applications, for example, to quantum cosmology.

\paragraph{Relation to other recent work:} Recently, axion wormholes were the foundation of a proposed imaginary distance bound~\cite{DiUbaldo:2026rly, Maldacena:2026jqd}, requiring that semiclassical quantum field theory breaks down before a certain critical imaginary timelike distance is traversed in complexified field space. This was used to argue for a version of the {\em Axion} WGC originally proposed in~\cite{ArkaniHamed:2006dz} (with a quantitative coefficient originally proposed in~\cite{Montero:2015ofa}). Our investigation was directly motivated by this work, and by the intuition that the Weak Gravity Conjecture for gauge fields (rather than axions) should be more closely tied to extremal instantons than to wormholes, since the WGC is formulated by comparison to extremal black holes. One of our results is that the imaginary distance bound is not strong enough to imply the WGC for dimensionally reduced gauge theories. Extremal instantons have the advantage of providing semiclassical solutions for generic moduli couplings in the $D$ dimensional theory. However, at this stage, our arguments are less sharp than the positivity bound of~\cite{DiUbaldo:2026rly}. 

As this paper was nearing completion, two other papers appeared giving gravitational path integral arguments for the WGC~\cite{DiUbaldo:2026lcl} and its magnetic counterpart~\cite{Herderschee:2026mwz}. These arguments apply to Einstein-Maxwell theory, rather than cases with generic moduli dependence. It would be interesting to explore generalizations of these arguments to theories with moduli, and to assess whether they can be related to our results on extremal instantons.

\paragraph{Outline:} In \S\ref{sec:review}, we review black holes and gravitational instantons and establish our conventions. In \S\ref{sec:extremalinstantons}, we present new results on extremal gravitational instanton solutions in theories with general moduli-dependent kinetic terms. In \S\ref{sec:extremalBH}, we present the general axion-dependent formula for the mass of $(D-1)$-dimensional extremal black holes in terms of the masses in $D$ dimensions, and show that the mass formula factors in terms of the action of extremal instantons. In \S\ref{sec:catastrophe}, we interpret the results. We argue that there is always a null surface in complexified field space, the extremality horizon, along which the action of infinitely many extremal instanton solutions and the mass of an infinite tower of extremal black holes both go to zero. We further point out that superextremal states satisfying the Weak Gravity Conjecture can alter the conclusions of semiclassical calculations based on the extremal instantons. In \S\ref{sec:boundaries}, we examine examples (both in EFT, and in string theory) and  suggest a more general principle requiring local quantum field theory to break down at boundaries of the complexified field space which are connected to the infinite-distance boundaries of the real field space by null geodesics. In \S\ref{sec:discussion}, we offer a discussion and concluding remarks.

\section{Review and conventions}
\label{sec:review}

In this section, we review properties of black holes and gravitational instantons for theories in which gauge fields and axions have general, moduli-dependent kinetic terms. Expert readers may find skimming this section useful to establish notation, before turning to our new results in \S\ref{sec:extremalinstantons}. 

\subsection{Black holes and (quasi)extremality}

The Weak Gravity Conjecture proposes that, in any direction in the charge lattice of a gauge theory consistently interacting with quantum gravity, there must exist particles whose charge-to-mass ratio is larger than that of an extremal black hole with a very large multiple of the same charge~\cite{ArkaniHamed:2006dz, Cheung:2014vva, Harlow:2022ich}. For cases with no scalar moduli fields, this refers to the standard extremal Reissner-Nordstr\"om black holes, which have several special properties: they have zero Hawking temperature (i.e., zero surface gravity); they have the minimum mass for a given charge; and two identical black holes have zero long-range self-force. We will be interested in a more general case, where the gauge couplings are controlled by the values of scalar moduli fields. In this case, the derivation of the extremality bound is somewhat more complicated. Here we will present a brief review; for more details, see~\cite{Heidenreich:2020upe, Harlow:2022ich}.

In general, we consider a set of $n_v$ U(1) gauge fields $A^a$ with field strengths $F^a$, and $n_s$ scalar moduli fields $\chi^i$. We always normalize U(1) gauge fields so that electric charges are integers, and hence $\int_\Sigma F^a \in 2\pi \ZZ$ for any 2-cycle $\Sigma$. The two-derivative action for these fields coupled to gravity (in mostly-plus Lorentzian signature) is
\begin{equation} \label{eq:twoderivaction}
S_\mathrm{gauge} = \int d^Dx\,\sqrt{|g|} \left(\frac{1}{2 \kappa_D^2} \mathcal{R} - \frac{1}{4} t_{ab}(\chi) F^a_{\mu \nu} F^{b \mu \nu} - \frac{1}{2} \mathfrak{g}_{ij}(\chi) \partial_\mu \chi^i \partial^\mu \chi^j \right).
\end{equation}
Here $\mathcal{R}$ is the Ricci scalar, $a, b \in \{1, \ldots, n_v\}$, $i, j \in \{1, \ldots, n_s\}$. The parameter $\kappa_D$ is related to the $D$-dimensional (reduced) Planck scale $M_D$ via
\begin{equation}
\frac{1}{\kappa_D^2} = M_D^{D-2}.
\end{equation}
To simplify some equations we also introduce the notation
\begin{equation}
k_D = \frac{D - 3}{D - 2} \kappa_D^2.
\end{equation}
A black hole can be labeled by electric charges 
\begin{equation}
Q_a = \int_{\Sigma} t_{ab}(\chi) \star F^b \in \ZZ,
\end{equation}
where $\Sigma$ is a $(D-2)$-dimensional surface surrounding the black hole. In the special case $D = 4$ we could extend~\eqref{eq:twoderivaction} with $\theta$-terms for the gauge fields, and consider black holes that have general dyonic charges (see, e.g.,~\cite{Heidenreich:2020upe}), but we will not do so here to avoid complicating our notation further.

In this general context, it is difficult to make general statements about extremal black holes, i.e., the lowest-mass black holes of a given charge. A useful, tractable approach is to instead focus on {\em quasiextremal} black holes, which have either zero Hawking temperature (surface gravity) or zero entropy (i.e., horizon area). This generalizes some important properties of extremal Reissner-Nordstr\"om black holes: spherically symmetric quasiextremal black holes have zero self-force. Furthermore, truly extremal black holes are necessarily quasiextremal.

Quasiextremal black hole solutions appear in families with mass parametrized by a function of the asymptotic values of moduli, $M(\chi_\infty)$. This function is sometimes referred to as a ``fake superpotential''~\cite{Ceresole:2007wx,Andrianopoli:2007gt,Andrianopoli:2009je,Andrianopoli:2010bj,Trigiante:2012eb}. It obeys an equation determined by the zero self-force condition:
\begin{equation} \label{eq:zeroforce}
k_D M^2(\chi) + \mathfrak{g}^{ij}(\chi) \partial_i M(\chi) \partial_j M(\chi) = Q^2(\chi) \equiv t^{ab}(\chi) Q_a Q_b.
\end{equation}
Here $\partial_i$ denotes $\partial / \partial \chi^i$. In general, a given fake superpotential $M(\chi_\infty)$ may only be valid on a subset of the moduli space, associated with stable attractor values of the scalar fields on the horizon, $\chi^i_h$. $M(\chi)$ attains its global minimum at $\chi^i_h$.  A set of different fake superpotentials, $M_a(\chi)$, cover the moduli space, with each having an attractor basin. The true extremality bound for a given charge $Q_a$ is then $M_\textsc{BH} \geq \min_{\{a\}} M_a(\chi)$. While the global properties of fake superpotentials and their attractor basins across the moduli space are interesting, in this paper we will focus on the local property~\eqref{eq:zeroforce}.

\subsubsection{Example: dilatonic black holes}  \label{subsubsec:dilatonic}

The Einstein-Maxwell-dilaton system is a well-studied example of a gauge theory with a nontrivial coupling to a modulus field; early references include~\cite{Gibbons:1982ih, Myers:1986un, Gibbons:1987ps, Garfinkle:1990qj, Horowitz:1991cd, Lu:1993vt, Duff:1993ye, Duff:1996hp}. In this case, we consider a single canonically normalized modulus $\chi$ and a single gauge field $A$, with kinetic term
\begin{equation}
-\frac{1}{4 e_D^2} \int d^Dx\,\sqrt{-g}\, \E^{-2 \kappa_D \alpha_D \chi} F_{\mu \nu}F^{\mu \nu},
\end{equation}
with $\alpha_D$ a constant.\footnote{The somewhat unusual normalization of the factor in the exponential is to match a commonly-used convention in the literature in which $\alpha$ denotes the rate of exponential decay of the mass scale of a tower with respect to the canonically normalized field $\chi$ in Planck units~\cite{Ooguri:2006in}, assuming the tower saturates the WGC.} In this case, it is straightforward to see that a solution of the zero self-force condition~\eqref{eq:zeroforce} is
\begin{equation}
M(\chi_\infty) = \frac{\sqrt{\gamma_D(\alpha_D)}\, e_D |Q|}{\kappa_D}\, \E^{\kappa_D \alpha_D \chi_\infty}, \quad \text{where} \quad \gamma_D(\alpha_D) \equiv \biggl[\alpha_D^2 + \frac{D-3}{D-2}\biggr]^{-1}. \label{eqn:EMDmassfunc}
\end{equation}
This matches the ADM mass computed from an explicit, extremal classical black hole solution. In these solutions, $\chi(r) \to -\infty$ at the horizon, i.e., the gauge coupling goes to zero there. This, in turn, implies that $M(\chi) \to 0$ at the horizon.

\subsubsection{Example: generalized dilatonic black holes} \label{subsec:genEMD}

There is a simple but informative generalization of the Einstein-Maxwell-dilaton system that
shows up in multiple places in string theory. We consider $n_v$ U(1) gauge fields $A^a$ coupled to $n_s = n_v$ dilaton-like moduli $\chi^i$, with the action
\begin{equation}
S_\mathrm{gauge} = \int d^Dx\,\sqrt{|g|} \left(\frac{1}{2 \kappa_D^2} \mathcal{R} - \sum_{a=1}^{n_v} \frac{1}{4 e_a^2} 
\E^{- 2 \kappa_D\vec{\alpha}^a \cdot \vec{\chi}} F^a_{\mu \nu} F^{a \mu \nu} - \sum_{i=1}^{n_s} \frac{1}{2}  \partial_\mu \chi^i \partial^\mu \chi^i \right), \label{eqn:SgenEMD}
\end{equation}
for constant $n_s$-dimensional vectors $\vec{\alpha}^a$ satisfying
\begin{equation}
  \vec{\alpha}^a \cdot \vec{\alpha}^b = - \frac{D - 3}{D - 2} \qquad (a \neq
  b). \label{eqn:alphacond}
\end{equation}
In this case, one can show that
\begin{equation}
  M (\vec{\chi}_{\infty}) = \sum_a \frac{\sqrt{\gamma_a} e_a | Q_a
  |}{\kappa_D} \E^{\kappa_D  \vec{\alpha}^a \cdot \vec{\chi}_{\infty}},\quad\text{where}\quad \gamma_a \equiv \left( | \vec{\alpha}^a |^2 + \frac{D - 3}{D - 2} \right)^{- 1}\,;
\end{equation}
see appendix~\ref{app:genEMD}. The resulting black hole solutions are analogous to the dilatonic ones considered above. For generic charges where no $Q_a$ is zero, at the horizon, $\vec{\chi} \to - \infty \vec{\beta}$ where
\begin{equation}
    \vec{\beta} \equiv \sum \gamma_a \vec{\alpha}^a \,,
\end{equation}
so the gauge couplings again go to zero there, as does $M(\vec{\chi})$.

The above discussion assumes that $\vec{\beta} \ne 0$, which implies that the vectors $\vec{\alpha}^a$ are linearly independent. If instead $\vec{\beta}$ vanishes then there is a single linear relation between the $\vec{\alpha}^a$, so only $n_s = n_v -1$ scalars couple to the gauge fields. Note that this corresponds to saturating the inequality
\begin{equation}
|\vec\beta|^2 \ge 0 \quad \Longrightarrow \quad \sum_a \gamma_a \le \frac{D-2}{D-3} . \label{eqn:genEMDgammacons}
\end{equation}
In this case, the scalars flow to the attractor point
\begin{equation}
\vec{\chi}_h = \frac{1}{\kappa_D} \sum_a \gamma_a \log \left| \frac{\sqrt{\gamma_a}}{e_a Q_a}\right|\vec{\alpha}^a ,
\end{equation}
at the horizon, so the gauge couplings and $M(\vec{\chi})$ remain finite. Although they couple to moduli, such black hole solutions are more closely analogous to those of Einstein-Maxwell gravity, which we recover in the special case $n_v = 1$.

The case $\gamma_a = 1/2$ appears in numerous string theory examples. Most famously, for $D=5$ and $n_v = n_s + 1 = 3$ we obtain the EFT corresponding to the three-charge BPS black holes studied in \cite{Strominger:1996sh}. Likewise $D=4$ and $n_v = n_s + 1 = 4$ gives the EFT corresponding to the four-charge BPS black holes studied in \cite{Maldacena:1996gb}.

\subsection{Gravitational instantons and wormholes}
\label{subsec:gravinstreview}

\subsubsection{Axions, duality, and analytic continuation}

Next, we turn to a theory of $n_a$ periodic axion fields, $\theta^a \cong \theta^a + 2\pi$, coupled to $n_m$ scalar moduli fields, $\phi^i$. We will label the number of spacetime dimensions by $d$, anticipating that we will study the case $d = D - 1$ of dimensional reduction of~\eqref{eq:twoderivaction}. Then the two-derivative action of interest, in physical Lorentzian signature with real scalar fields, is
\begin{equation} \label{eq:twoderivactionaxion}
S_\mathrm{axion} = \int d^dx\,\sqrt{|g|} \left(\frac{1}{2 \kappa_d^2} \mathcal{R} - \frac{1}{2} \mathfrak{f}_{ab}(\phi) \partial_\mu \theta^a \partial^\mu \theta^b - \frac{1}{2} G_{ij}(\phi) \partial_\mu \phi^i \partial^\mu \phi^j \right).
\end{equation}
Here $a, b \in \{1, \ldots, n_a\}$, $i, j \in \{0, \ldots ,n_m - 1\}$. (The shift to a zero offset in numbering the scalar moduli is for convenience in discussing dimensional reduction, below.) In this case, there is not a Lorentzian analogue of a black hole. The closest analogue is a Euclidean gravitational instanton solution~\cite{Giddings:1987cg},
which carries ``electric charge'' under an axion. However, these solutions are most straightforwardly understood by first dualizing the axions to $(d-2)$-form gauge fields $B_a$, which have Euclidean action
\begin{equation} \label{eq:SEBfield}
    S_\mathrm{dual}^{(E)} = \int d^dx\,\sqrt{|g|}\left(-\frac{1}{2\kappa_d^2} \mathcal{R} + \frac{1}{2} G_{ij}(\phi) \partial_\mu \phi^i \partial^\mu \phi^j \right) + \int \frac{1}{2 (2\pi)^2} \mathfrak{f}^{ab}(\phi) H_a \wedge \star H_b,  
\end{equation}
where $H_a = \rmd B_a$ is a $(d-1)$-form field strength, and the superscript $(E)$ is a reminder that this is a Euclidean action. The factors of $2\pi$ in the relation between the kinetic matrix of the $B$ fields and the inverse kinetic matrix of the $\theta$ fields arise from Dirac quantization. The duality relationship is
\begin{equation}
    \frac{1}{2\pi} H_a = \iu \,\mathfrak{f}_{ab}(\phi)\star \rmd \theta^b, \label{eq:dualityrelation}
\end{equation}
where the factor of $\iu$ is particular to Euclidean signature. Euclidean instantons have magnetic charge under the $B$ fields:
\begin{equation}
    \frac{1}{2\pi} \int_{\Sigma} H_a = q_a \in \mathbb{Z},
     \label{eq:instantonchargemag}
\end{equation}
where $\Sigma$ is a $(d-1)$-dimensional surface surrounding the center of the instanton. In the $B$ duality frame, the fields in the instanton solution are real-valued and the solution has a clear semiclassical interpretation, as recently emphasized in~\cite{Witten:2026twr} (see also the earlier works~\cite{Coleman:1989zu, Arkani-Hamed:2007cpn}). 

Although the physical interpretation of the instanton solutions is simplest in the $B$ duality frame, certain aspects of the solutions are easier to discuss in the $\theta$ duality frame, where we can treat all scalar fields on an equal footing. In particular, it is useful to define  fields $\vartheta^a$ that are real when the axion field $\theta^a$ takes purely imaginary values:
\begin{equation}
    \vartheta^a = \iu \theta^a,
\end{equation}
and to study the Euclidean action
\begin{equation}
\label{eq:SEtaufield}
    S_\mathrm{axion}^{(E)} = \int d^dx\,\sqrt{|g|}\left(-\frac{1}{2\kappa_d^2} \mathcal{R}  - \frac{1}{2} \mathfrak{f}_{ab}(\phi)\partial_\mu \vartheta^a \partial^\mu \vartheta^b + \frac{1}{2} G_{ij}(\phi) \partial_\mu \phi^i \partial^\mu \phi^j\right).  
\end{equation}
This is the analytic continuation of~\eqref{eq:twoderivactionaxion} to Euclidean spacetime and to imaginary values of the axion, here treated as real values of the $\vartheta^a$ fields (which have a ``wrong-sign'' kinetic term).

The duality relation~\eqref{eq:dualityrelation} maps classical solutions of the equations of motion derived from the $B$-frame action~\eqref{eq:SEBfield} to classical solutions of the equations of motion derived from the $\vartheta$-frame action~\eqref{eq:SEtaufield}. However, the actions are different, and in particular they take different values when evaluated on classical solutions. The trace of the Einstein equations implies that the integrand of~\eqref{eq:SEtaufield} is equal to zero on-shell. The duality relation~\eqref{eq:dualityrelation} implies that
\begin{equation} \label{eq:dualsquares}
    \frac{1}{(2\pi)^2}\mathfrak{f}^{ab}(\phi) \,H_a \wedge \star H_b = \mathfrak{f}_{ab}(\phi)\, \rmd \vartheta^a \wedge \star \rmd \vartheta^b,
\end{equation}
so {\em on-shell}, we have
\begin{equation} \label{eq:onshellinstantonaction}
   \left.S_\mathrm{dual}^{(E)}[B] \right|_{\mathrm{on-shell}} =  S_\mathrm{dual}^{(E)}[B] - S_\mathrm{axion}^{(E)}[\vartheta(B)] = \int\frac{1}{(2\pi)^2} \mathfrak{f}^{ab}(\phi) H_a \wedge \star H_b.
\end{equation}
In particular, consider a spherically-symmetric instanton solution for which
\begin{equation}
ds_d^2 = dr^2 + a(r)^2 d\Omega_{d-1}^2, \quad \phi^i = \phi^i(r), \quad H_a = 2\pi q_a \frac{\mathrm{vol}_{\mathrm{S}^{d-1}}}{\Omega_{d-1}},
\end{equation}
where $\mathrm{vol}_{\mathrm{S}^{d-1}}$ is the volume form of a unit-radius $(d-1)$-sphere and $\Omega_{d-1} \equiv \int_{\mathrm{S}^{d-1}} \mathrm{vol}_{\mathrm{S}^{d-1}}$. Then
\begin{equation} \label{eq:onshellinstantonactionspherical}
   \left.S_\mathrm{dual}^{(E)} \right|_{\mathrm{on-shell}} = \frac{1}{\Omega_{d-1}} \int \frac{1}{a(r)^{d-1}} q_a \mathfrak{f}^{ab}(\phi(r))q_b\,dr.
\end{equation}
This formula will be very useful to us in \S\ref{sssec.geninstaction}. We also note that one could view this in terms of $\vartheta(B)$, using~\eqref{eq:dualsquares},~\eqref{eq:dualityrelation}, and~\eqref{eq:instantonchargemag} as:
\begin{equation} 
\left.S_\mathrm{dual}^{(E)}[\vartheta(B)] \right|_{\mathrm{on-shell}} = q_a \int \rmd \vartheta^a(r) = q_a \Delta \vartheta^a,
\end{equation}
the form in which the result was presented in~\cite{Arkani-Hamed:2007cpn}. 

Thus far, we have specified bulk actions but have not mentioned boundary terms. For the gravitational action, we should include the Gibbons-Hawking-York surface term, but it will not contribute in the solutions of interest to us (extremal gravitational instantons or wormholes, as explained below). The original action~\eqref{eq:twoderivactionaxion} manifestly has a continuous shift symmetry $\theta^a \mapsto \theta^a + \mathrm{const}$, so we can add a constant to $\theta^a$ in any classical solution to obtain a new solution with any chosen asymptotic value $\theta^a(r \to \infty) = \theta_\infty^a$. In the scalar frame, this is simply a Dirichlet boundary condition. As explained in~\cite{Witten:2026twr}, in the $B$-field frame with action~\eqref{eq:SEBfield} this corresponds to inserting a factor of
\begin{equation}
    \exp\left(\frac{\iu \theta^a_\infty}{2\pi} \int_{\mathrm{S}^{d-1}_\infty} H_a\right)  = \exp(\iu q_a \theta^a_\infty)
\end{equation}
in the path integral. In other words, we will effectively study the action
\begin{equation} \label{eq:Sfull}
    S^{(E)}_\mathrm{full} = S^{(E)}_\mathrm{dual} - \int_{\mathrm{S}^{d-1}_\infty} \frac{\vartheta^a_\infty}{2\pi} H_a,
\end{equation}
focusing on solutions of fixed instanton charge~\eqref{eq:instantonchargemag}. We then recognize that $S^{(E)}_\mathrm{dual}$ evaluated on the classical solution is the reduced action $S$ that suppresses semiclassical effects, which carry a factor $\exp(-S + \iu q_a \theta_\infty^a)$ at real $\theta_\infty^a$.

\subsubsection{Euclidean solutions for general mixed-signature scalar theories}

The problem of finding Euclidean gravitational instanton and wormhole solutions has a convenient formulation in terms of geodesics in scalar field space~\cite{Arkani-Hamed:2007cpn} (for further discussion of these solutions from different points of view, see, e.g.,~\cite{Giddings:1988cx, Lee:1988ge, Abbott:1989jw, Coleman:1989zu, Kallosh:1995hi, Gutperle:2002km, Bergshoeff:2004pg, Bergshoeff:2004fq, Hebecker:2015rya, Hebecker:2016dsw, Hebecker:2018ofv, Loges:2022nuw, Andriolo:2022rxc, Jonas:2023qle,  Hertog:2024nys, Marolf:2025evo, Witten:2026twr}). Instead of distinguishing between axions and other moduli as we did in~\eqref{eq:SEtaufield}, we consider a general set of scalar fields $\varphi$ with a metric $\mathcal{G}$ of indefinite signature. We then take the Euclidean action
\begin{equation} \label{eq:genscalar}
S^{(E)}_\mathrm{scalar} = \int d^dx\,\sqrt{|g|} \left(-\frac{1}{2 \kappa_d^2} \mathcal{R} + \frac{1}{2} \mathcal{G}_{IJ} \partial_\mu \varphi^I \partial^\mu \varphi^J\right).
\end{equation}
The trace of the Einstein equation implies that $\frac{1}{2\kappa_d^2} \mathcal{R} = \frac{1}{2} \mathcal{G}_{IJ} \partial \varphi^I \partial \varphi^J$, so $S^{(E)}_\mathrm{scalar} = 0$ on-shell. However, as we discussed above, the action in a dual frame may be nonzero, and boundary terms can play an important role.

We search for spherically symmetric metrics of the form
\begin{equation}
ds_d^2 = dr^2 + a(r)^2 d\Omega_{d-1}^2, \quad \varphi^I = \varphi^I(r).
\end{equation}
The solutions are characterized by a constant $C$, with: 
\begin{align}
\left(\frac{da}{dr}\right)^2 - 1 -  \frac{C\kappa_d^2}{(d-1)(d-2) a^{2d-4}} &= 0, \qquad
\mathcal{G}_{IJ} \frac{d\phi^I}{dr} \frac{d\phi^J}{dr} = \frac{C}{a^{2d-2}}.
\end{align}
The scalar fields follow geodesics with respect to the moduli space metric $\mathcal{G}_{IJ}$, in terms of an affine parameter $\lambda$: 
\begin{equation} \label{eq:geodesic}
\frac{d^2 \phi^I}{d\lambda^2} + \Gamma^I_{\,JK} \frac{d\phi^J}{d\lambda} \frac{d\phi^K}{d\lambda} = 0, \quad \text{where}\quad d\lambda = -\frac{1}{\Omega_{d-1}} \frac{dr}{a(r)^{d-1}}.
\end{equation}
Notice that we could rescale the affine parameter $\lambda$ by any constant, without altering the form of the geodesic equation. The constant prefactor here is chosen to simplify later equations.
There are three qualitatively different types of solutions, depending on the constant $C$:
\begin{itemize}
\item $C > 0$: Spacelike geodesics in scalar field space correspond to cored instanton solutions, with a curvature singularity at $r = 0$.
\item $C = 0$: Null geodesics in scalar field space correspond to {\em extremal gravitational instanton} solutions. In this case $a(r) = r$, so the metric is exactly flat. There is still a singular source for the scalar field at $r = 0$.
\item $C < 0$: Timelike geodesics in scalar field space correspond to wormhole solutions with two asymptotically flat regions. In this case, $a(r)^2 \to r^2$ at $r \to \pm \infty$, and the wormhole attains a minimum throat size $a_0 = a(r = 0)$ in the center.
\end{itemize}
The $C = 0$ extremal gravitational instanton solutions will play a central role in the remainder of this paper. 

\subsubsection{Summary: finding solutions and evaluating the action}

Because we have been jumping back and forth between several actions (Lorentzian and Euclidean, axion frame or $B$-field frame), let us briefly summarize our procedure. We will be interested in finding semiclassical extremal instanton solutions. These are fixed-charge solutions to the Euclidean $B$-field action~\eqref{eq:SEBfield}, supplemented with a boundary term as in~\eqref{eq:Sfull}. These instanton solutions, viewed as saddles in the Euclidean path integral, are accompanied by a factor of $\exp(-S + \iu q_a \theta^a_\infty)$, where $S$ is the reduced action~\eqref{eq:SEBfield} evaluated on-shell. For real values of the asymptotic axion $\theta^a_\infty$, the effects of these saddles are suppressed by the exponential of the reduced action $S$. For sufficiently large imaginary values of the axion, the contributions from these saddles can become unsuppressed.

To find classical solutions, we will use the general strategy of searching for geodesics in scalar field space with the action~\eqref{eq:SEtaufield}, viewed as a special case of~\eqref{eq:genscalar}, with specified boundary values of the axion $\theta^a_\infty$ and the other moduli. We view these solutions as a method to find solutions for the $B$-field via~\eqref{eq:dualityrelation}, rather than interpreting them as semiclassical saddles in their own right, due to the subtleties discussed in~\cite{Witten:2026twr}.

\subsection{Dimensional reduction}\label{subsec:DRreview}

An action of the form~\eqref{eq:twoderivaction}, dimensionally reduced on a circle with coordinate $y \cong y + 2 \pi R$ and metric
\begin{equation} \label{eq:circlemetric}
ds_D^2 = \exp\left(-\frac{2 \rho(x)}{d-2}\right) ds_d^2 + \exp(2\rho(x)) dy^2
\end{equation}
gives rise to a scalar action of the form~\eqref{eq:twoderivactionaxion}. The correspondence of fields and their counting is
\begin{equation}
n_a = n_v; \quad \theta^a = \int_{S^1} A^a; \quad n_m = n_s + 1; \quad \phi^i = \chi^i~(i \in \{1, \ldots, n_s\}); \quad \phi^0 = \rho,
\end{equation}
and the correspondence of couplings is 
\begin{equation} \label{eq:couplingdimred}
\frac{1}{\kappa_d^2} = \frac{2\pi R}{\kappa_D^2}; \quad \mathfrak{f}_{ab} = \frac{1}{2\pi R} \E^{-2 \rho} t_{ab}; \quad G_{00} = \frac{d-1}{(d-2) \kappa_d^2}; \quad G_{ij} = 2 \pi R \mathfrak{g}_{ij}; \quad G_{0i} = 0,
\end{equation}
where $i, j \in \{1, \ldots, n_s\}$ in the last two equations. 

The dimensionally reduced theory also includes U(1) gauge fields $\mathsf{A}^a$ arising from the $A^a$ as well as the Kaluza-Klein gauge field $\mathsf{A}^0(x)$. To consider these fields, we need to refine the ansatz~\eqref{eq:circlemetric} (see, e.g.,~\cite{Heidenreich:2015nta}):
\begin{equation} \label{eq:circlemetric2}
ds_D^2 = \exp\left(-\frac{2 \rho(x)}{d-2}\right) ds_d^2 + \exp(2\rho(x)) (dy+R\mathsf{A}^0)^2, \quad A^a = \mathsf{A}^a + \frac{\theta^a}{2\pi}\left(\frac{dy}{R} + \mathsf{A}^0\right).
\end{equation}
The gauge field kinetic terms in the lower-dimensional theory take the form
\begin{equation}
    \int d^dx\sqrt{|g|} \left(-\frac{2\pi R}{4} \E^{\frac{2\rho}{d-2}} t_{ab}(\chi)\bar{F}^a_{\mu \nu}\bar{F}^{b\mu\nu} - \frac{1}{4e_\mathrm{KK}^2} \E^{2\frac{d-1}{d-2}\rho} H_{\mu \nu}H^{\mu \nu}\right) 
    \label{eq:gaugekineticd}
\end{equation}
where
\begin{equation}
    \frac{1}{e_\mathrm{KK}^2} = \frac{1}{2 \kappa_d^2} R^2,
\end{equation}
$H = \mathrm{d}\mathsf{A}^0$ is the field strength of the Kaluza-Klein gauge field, and 
\begin{equation} \label{eq:Stueckelbergfieldstrength}
    \bar{F}^a = \rmd \mathsf{A}^a + \frac{\theta^a}{2\pi} H
\end{equation}
is the gauge-invariant field strength of $\mathsf{A}^a$ in the dimensionally reduced theory, with modified Bianchi identity
\begin{equation}
    \mathrm{d} \bar{F}^a = \frac{1}{2\pi} H \wedge \mathrm{d}\theta^a.
\end{equation}
This reflects that there is a monodromy in the theory: the shift $\theta^a \mapsto \theta^a + 2\pi$ is accompanied by $\mathsf{A}^a \mapsto \mathsf{A}^a - \mathsf{A}^0$. We can repackage~\eqref{eq:gaugekineticd} in the form 
\begin{equation}
    \int d^dx\sqrt{|g|} \left(-\frac{1}{2} \mathsf{t}_{\alpha \beta}(\chi,\rho,\theta)\, \mathrm{d}\mathsf{A}^\alpha \wedge \star \mathrm{d}\mathsf{A}^\beta\right)
\end{equation}
where the indices $\alpha, \beta$ now run from $0$ to $n_v$. The right-hand side of the self-force condition~\eqref{eq:zeroforce} involves the inverse of $\mathsf{t}_{\alpha \beta}$. A simple computation shows that
\begin{equation} \label{eq:QSqKKtheta}
\mathsf{t}^{\alpha \beta}Q_\alpha Q_\beta = \frac{1}{2\pi R} \E^{-\frac{2\rho}{d-2}} t^{ab}Q_a Q_b + \frac{2 \kappa_d^2}{R^2} \E^{-2\frac{d-1}{d-2}\rho}\left(n - \frac{1}{2\pi} Q_a \theta^a\right)^2,
\end{equation}
where $Q_a$ labels the charges under the $D$-dimensional gauge fields and $n = Q_0$ is the Kaluza-Klein charge.

\section{Extremal gravitational instanton solutions}
\label{sec:extremalinstantons}

In this section, we show that extremal gravitational instanton solutions can be realized as gradient flows. We apply this result to characterize extremal gravitational instanton solutions in the $d$-dimensional circle compactification~\eqref{eq:twoderivactionaxion} of a $D$-dimensional theory of gauge fields~\eqref{eq:twoderivaction}. In particular, we show that these extremal gravitational instantons correspond in a precise way to the worldlines of extremal black hole solutions of the $D$-dimensional theory, wrapped on a circle.

This section is organized by increasing specificity: in \S\ref{subsec:extremalinstantongeneral}, we show that extremal instantons in $d$ dimensions can be described in terms of gradient flows of a scalar function $\mathcal{D}(\varphi)$, which determines the extremal instanton action. In \S\ref{subsec:reduction}, we specialize to the case of a dimensional reduction from $D$ to $d=D-1$ dimensions. In \S\ref{subsec:EinsteinMaxwelldilaton}, we specialize even further to the case where the $D$-dimensional theory is an Einstein-Maxwell-dilaton theory, as an illustrative example.

\subsection{Extremal instantons and gradient flows}
\label{subsec:extremalinstantongeneral}

Recall from \S\ref{subsec:gravinstreview} that  gravitational instanton solutions correspond to  geodesics in the general scalar field space~\eqref{eq:genscalar}. In this subsection, we explain how these geodesics may be related to gradient flows.

We rely on a general result on geodesic gradient flows~\cite{Etheredge:2023zjk}: given a scalar function $\mathcal{D}(\varphi)$ whose gradient has constant length, i.e., such that
\begin{equation}
\mathcal{G}^{IJ} \partial_I \mathcal{D} \partial_J \mathcal{D} = k,
\label{GDkeq}
\end{equation}
then a solution to the gradient flow equation
\begin{equation} \label{eq:gradflow}
\frac{d \varphi^I}{d\lambda} = -\mathcal{G}^{IJ} \partial_J \mathcal{D}
\end{equation}
is a geodesic. If $k = 0$, it is a null geodesic, corresponding to an extremal instanton, and $\mathcal{D}$ is constant along the flow. (Our usual intuition that quantities always decrease along a gradient flow does not apply for mixed-signature metrics.)

\subsubsection{The instanton action}\label{sssec.geninstaction}

Consider a scalar function $\mathcal{D}(\varphi)$ that obeys~\eqref{GDkeq} with $k = 0$, i.e.,
\begin{equation}
    \mathcal{G}^{IJ} \partial_I \mathcal{D} \partial_J \mathcal{D} = 0, \label{GDk0eq}
\end{equation}
and thus generates null geodesics in scalar field space as gradient flows. We will search for such a function $\mathcal{D}(\varphi)$ for which the null geodesics may be interpreted as extremal instantons.
Specifically, let us separate our scalar fields into ``scalars'' $\phi^i$ and ``axions'' $\vartheta^a$, with
\be \label{eq:Dfunction}
\mathcal{D} = \mathcal{D}_\mathrm{scalar}(\phi^i) + \mathcal{D}_\mathrm{axion}(\vartheta^a)\,,~~~~\mathcal{D}_\mathrm{axion}(\vartheta^a) = -q_a \vartheta^a\,.
\ee
One way to justify this axion dependence is to note that a spherically symmetric $(d-1)$-form field strength $H_a =2\pi q_a \frac{\mathrm{vol}_{\mathrm{S}^{d-1}}}{\Omega_{d-1}}$ implies, through~\eqref{eq:dualityrelation}, that
\begin{equation}
    \rmd \vartheta^a = \mathfrak{f}^{ab}q_b \frac{\rmd r}{\Omega_{d-1}a(r)^{d-1}} = -\mathfrak{f}^{ab}q_b \rmd \lambda.
\end{equation}
Using $\mathcal{G}^{ab} = -\mathfrak{f}^{ab}$ (since the axion fields in the scalar problem have wrong-sign kinetic terms), the gradient flow equation~\eqref{eq:gradflow} is consistent with this if $\partial_a \mathcal{D} = -q_a$, which holds for the choice~\eqref{eq:Dfunction}.

We are now equipped with $\mathcal{D}_\mathrm{axion}$ but not yet with $\mathcal{D}_\mathrm{scalar}$. Our approach will be to assume that such a function exists with the desired property~\eqref{GDk0eq}. Given the extremal instanton defined by a solution to the gradient flow equation~\eqref{eq:gradflow}, we will compute the Euclidean action as summarized in \S\ref{subsec:gravinstreview} above, and find that the reduced action is determined (on-shell) by the change $\Delta \mathcal{D}_{\rm scalar}$ of the scalar function $\mathcal{D}_{\rm scalar}$ over the course of the gradient flow. This justifies, a posteriori, the construction of our solutions, with $\mathcal{D}_{\rm scalar}$ determined by the reduced action of classical solutions with specified asymptotic field values, much as the fake superpotential for extremal black holes is given by the mass of an extremal solution with specified asymptotic field values.

Thus we wish to show that, evaluated on the instanton solution,
\be
S^{(E)}_\mathrm{full} = \Delta \mathcal{D}_{\rm scalar} - q_a \vartheta^a_\infty \equiv \mathcal{D}_{\rm scalar}(r \to \infty) - \mathcal{D}_{\rm scalar}(r \to 0) - q_a \vartheta^a(r \rightarrow \infty)\,.
\label{SEfull}
\ee
Furthermore, $S^{(E)}_\mathrm{dual}$, the reduced action arising from the bulk contribution not including the boundary term, satisfies $S^{(E)}_\mathrm{dual} = \Delta \mathcal{D}_{\rm scalar}$.

From~\eqref{eq:onshellinstantonactionspherical} and~\eqref{eq:Sfull}, we have the action for an extremal instanton solution in the $(d-2)$-form frame (including the boundary term that effectively enforces a Dirichlet boundary condition on the axion): 
\begin{align}    \left.S_\mathrm{full}^{(E)} \right|_{\mathrm{on-shell}} &= \frac{1}{\Omega_{d-1}} \int_{r=0}^{r=\infty} \frac{1}{a(r)^{d-1}} q_a \mathfrak{f}^{ab}(\phi(r))q_b\,dr - q_a \vartheta^a_\infty \nonumber \\
&=-\frac{1}{\Omega_{d-1}} \int_{r=0}^{r=\infty} \mathcal{G}^{ab} \frac{\partial \mathcal{D}}{\partial \vartheta^a} \frac{\partial \mathcal{D}}{\partial \vartheta^b}\frac{dr}{a(r)^{d-1}}  - q_a \vartheta^a_\infty \nonumber \\
&= \int_{\lambda=\infty}^{\lambda=0} \mathcal{G}^{ab} \frac{\partial \mathcal{D}}{\partial \vartheta^a} \frac{\partial \mathcal{D}}{\partial \vartheta^b}d\lambda - q_a \vartheta^a_\infty.
\end{align}
In the second step, we have used $\frac{\partial \mathcal{D}}{\partial \vartheta^a} = -q_a$ and $\mathfrak{f}^{ab} = -\mathcal{G}^{ab}$. In the final step we rewrote the integral over $r$ as an integral over the affine parameter $\lambda$, which will allow us to make use of our gradient flow result. 

Next, we use that $\mathcal{G}^{IJ} \partial_I \mathcal{D} \partial_J \mathcal{D} = 0$ to replace a sum over axion terms with a sum over the scalar moduli terms:
\begin{align}
\left.S_\mathrm{full}^{(E)} \right|_{\mathrm{on-shell}} &= -\int_{\lambda=\infty}^{\lambda=0} \mathcal{G}^{ij} \frac{\partial \mathcal{D}}{\partial \phi^i} \frac{\partial \mathcal{D}}{\partial \phi^j}d\lambda - q_a \vartheta^a_\infty \nonumber \\
&= \int_{\lambda=\infty}^{\lambda=0} \frac{d \phi^i}{d\lambda} \frac{\partial \mathcal{D}}{\partial \phi^i}d\lambda - q_a \vartheta^a_\infty \nonumber \\
&= \int_{\lambda=\infty}^{\lambda=0} \frac{d\mathcal{D}_\mathrm{scalar}}{d\lambda} d\lambda - q_a \vartheta^a_\infty \nonumber \\
&= \mathcal{D}_\mathrm{scalar}(\lambda \to 0) - \mathcal{D}_\mathrm{scalar}(\lambda \to \infty)- q_a \vartheta^a_\infty \nonumber \\ &= \mathcal{D}_\mathrm{scalar}(r \to \infty) - \mathcal{D}_\mathrm{scalar}(r \to 0) - q_a \vartheta^a_\infty\,,
\end{align}
where in the second step, we used the gradient flow equation~\eqref{eq:gradflow}. This establishes the desired result \eqref{SEfull}.

Note that by using the gradient flow equation \eqref{eq:gradflow}, we may write 
\be
\frac{d}{d \lambda}  \mathcal{D}_\mathrm{scalar} =  \frac{d \phi^i}{d\lambda} \partial_i  \mathcal{D}_\mathrm{scalar} =  - \mathcal{G}^{ij}  \partial_i \mathcal{D}_\mathrm{scalar} \partial_j \mathcal{D}_{\rm scalar} = -\mathfrak{f}^{ab} q_a q_b < 0\,,
\label{eq:dDsdl}
\ee
where in the last equality we have used the constraint $\mathcal{G}^{IJ} \partial_I \mathcal{D} \partial_J \mathcal{D} = 0$ and set $\mathcal{D}_{\rm axion}(\vartheta^a) = - q_a \vartheta^a$, $\mathcal{G}^{ab} = - \mathfrak{f}^{ab}$. The result is manifestly negative.

\subsubsection{Vanishing self-force}

To conclude our general analysis of extremal instantons, we observe that extremal case $k=0$ of the condition \eqref{GDkeq} represents an extension of the zero self-force condition for higher-dimensional branes. For a $(p-1)$-brane of tension $T$ carrying charge $Q_a$ under a $p$-form gauge field, the zero self-force condition is given by:
\begin{equation} \label{eq:zeroforcegenp}
\kappa_D^2 \frac{p(D-p-2)}{D-2} T^2(\chi) + \mathfrak{g}^{ij}(\chi) \partial_i T(\chi) \partial_j T(\chi) = Q^2(\chi) \equiv t^{ab}(\chi) Q_a Q_b\,,
\end{equation}
where $\mathfrak{g}_{ij}$ is the metric on moduli space and $t^{ab}$ is the gauge kinetic matrix. Note that this is equivalent to \eqref{eq:zeroforce} via the replacement of $M \to T$, and $k_D \mapsto \kappa_D^2 p(D-p-2)/(D-2)$~\cite{Heidenreich:2019zkl, Heidenreich:2020upe}.

For instantons, which are charged under a $0$-form gauge field (an axion), we may analytically continue this formula to the case $p=0$ and identify the tension $T$ with the reduced instanton action $S$.
This leaves us with the simple condition
\begin{equation} \label{eq:zeroforceinstanton}
G^{ij}(\phi) \partial_i S(\phi) \partial_j S(\phi) = \mathfrak{f}^{ab}(\phi) q_a q_b
\end{equation}
for extremal instantons arising from the action~\eqref{eq:twoderivactionaxion}.\footnote{A familiar class of instantons with zero self-force are holomorphic instantons, which appear in 4d $\mathcal{N} = 1$ supersymmetric theories. In this case, the axion fields $\theta^a$ are paired with scalar moduli (``saxion'') fields $\sigma^a$, in chiral multiplets: $T^a = \sigma^a + \iu \theta^a + \ldots$, where the dots indicate additional terms involving the superspace coordinates. Any instanton effect in the superpotential, by holomorphy, is accompanied by a factor $\E^{-q_a \sigma^a - \iu q_a \theta^a}$, i.e., it has reduced action $S(\sigma) = q_a \sigma^a$. Furthermore, the metric on the space of $\sigma$ fields is equal (by supersymmetry) to that on the space of $\theta$ fields, i.e., $G_{ab} = \mathfrak{f}_{ab}$. It is then clear that~\eqref{eq:zeroforceinstanton} holds for such holomorphic instantons. For more recent  related work on ``EFT instantons,'' see~\cite{Lanza:2021udy, Martucci:2024trp}.}
Using the results of \S\ref{sssec.geninstaction}, we may identify
\be
\partial_i S = \partial_i \mathcal{D}\,,~~~~ \partial_a \mathcal{D} = - q_a\,, ~~~~ \mathcal{G}^{ij} = G^{ij}\,,~~~~\mathcal{G}^{ab} = -\mathfrak{f}^{ab}\,,
\ee
provided that $\mathcal{D}_\mathrm{scalar}(r \to 0)$ is independent of the asymptotic moduli (which we will show in our case of interest in \S\ref{subsec:reduction}).
With these replacements, we see that \eqref{eq:zeroforceinstanton} is equivalent to \eqref{GDkeq} with $k=0$. For further discussion of the zero self-force condition for instantons in the context of the axion WGC, see~\cite{Vittmann:2018zkf, Palti:2019pca, Hattab:2026ief, Etheredge:2026rio}.

\subsection{Extremal instantons from dimensional reduction}\label{subsec:reduction}

We now specialize the analysis of the previous subsection to the case of a dimensional reduction from $D$ to $d=D-1$ dimensions, as reviewed above in \S\ref{subsec:DRreview}. We will argue that, in this context, the locus $\mathcal{D} = 0$ represents a null surface along which the semiclassical instanton effect is unsuppressed.

We consider a set of scalar fields $\chi^i$, $\rho$ (the radion), and $\vartheta^a = \iu \theta^a$ (an analytically continued axion), for which
\begin{equation}
\mathcal{G}_{IJ} \rmd \varphi^I \rmd \varphi^J = 2 \pi R\, \mathfrak{g}_{ij} \rmd \chi^i \rmd \chi^j + \frac{d-1}{(d-2)\kappa_d^2} \rmd \rho^2 - \frac{1}{2\pi R} \E^{-2\rho} t_{ab} \rmd \vartheta^a \rmd \vartheta^b.
\end{equation} 
Consider an ansatz for the scalar function of the form
\begin{equation} \label{eq:D}
\mathcal{D} = \E^{\rho} 2\pi R M(\chi) - q_a \vartheta^a.
\end{equation}
This function is inspired by the action of the worldline of a $D$-dimensional charged particle of mass $M$ and charge $q$ wrapped on the compactification circle. We will return to this idea below, after using $\mathcal{D}$ to construct an extremal gravitational instanton, by checking that it indeed produces a semiclassical effect suppressed by $\exp(- \mathcal{D})$. 
From the ansatz~\eqref{eq:D}, we calculate
\begin{equation}
\mathcal{G}^{IJ} \partial_I \mathcal{D} \partial_J \mathcal{D} = 2\pi R\,\E^{2\rho} \left(\mathfrak{g}^{ij} \partial_i M \partial_j M + k_D M^2 - t^{ab} q_a q_b\right).
\end{equation}
We see that if we choose $M(\chi)$ to be a fake superpotential for the $D$-dimensional black holes, the equation~\eqref{eq:zeroforce} implies that $\mathcal{D}$ has a null gradient, so the corresponding gradient flows correspond to extremal gravitational instanton solutions. Thus, extremal gravitational instantons in $d$ dimensions descend from extremal black holes in $D$ dimensions.

By the general analysis of \S\ref{sssec.geninstaction}, the $d$-dimensional extremal instanton action is given by  
\be
\left.S_\mathrm{full}^{(E)} \right|_{\mathrm{on-shell}} = \mathcal{D}_\mathrm{scalar}(r \to \infty) - \mathcal{D}_\mathrm{scalar}(r \to 0) - q_a \vartheta^a_\infty\,.
\ee
From \eqref{eq:D}, we have $\mathcal{D}_\mathrm{scalar}(r \to \infty) =  e^{\rho_{\infty}} 2 \pi R\, M(\chi_\infty)$. We further claim that for the present case of extremal instantons arising from dimensional reduction of extremal black holes, $\mathcal{D}_\mathrm{scalar}(r \to 0) = 0$. To see this, we invoke \eqref{eq:dDsdl}, which in the present case implies
\begin{equation}
\frac{d}{d\lambda} (\mathcal{D}_\mathrm{scalar})  = \frac{d}{d\lambda}(2 \pi R\, \E^{\rho} M(\chi)) = -2 \pi R\, \E^{2\rho} t^{ab} q_a q_b < 0,
\label{eq:dSdlambda}
\end{equation}
so $\mathcal{D}_\mathrm{scalar}$ decreases monotonically along the gradient flow. Furthermore, using~\eqref{eq:zeroforce}, we have $t^{ab} q_a q_b \geq k_D M(\chi)^2$, so
\begin{equation}
\frac{d}{d\lambda} (\mathcal{D}_\mathrm{scalar}) = -2 \pi R\, \E^{2\rho} t^{ab} q_a q_b \leq -\frac{k_D}{2\pi R} \mathcal{D}_\mathrm{scalar}^2.
    \label{eq:dSdlambdabetter}
\end{equation}
This implies that $\mathcal{D}_\mathrm{scalar} \to 0$ as $\lambda \to \infty$ (scaling to zero at least as fast as $1/\lambda$).

Putting all of the pieces together, we find that an extremal black hole solution in $D$ dimensions yields a semiclassical instanton in $d$ dimensions of action
\begin{equation}
\exp(-S^{(E)}_\mathrm{full}) = \exp(-S^{(E)}_\mathrm{dual} + \iu q_a \theta^a_\infty) = \exp(-\mathcal{D}_\mathrm{scalar}(\phi_\infty) + \iu q_a \theta^a_\infty) = \exp(-\mathcal{D}(\varphi_\infty)).
\label{eq:semiclassicalaction}
\end{equation}
This shows what we have claimed: the locus where $\mathcal{D} = 0$ is a null surface along which the semiclassical instanton effect is unsuppressed.

\subsection{Einstein-Maxwell-dilaton theory on a circle}\label{subsec:EinsteinMaxwelldilaton}

We now specialize even further to the case where the parent $D$-dimensional theory is given by the Einstein-Maxwell-dilaton theory reviewed in \S\ref{subsubsec:dilatonic}. Upon compactification and analytic continuation, we have a field space metric and scalar function
\begin{subequations}
\begin{align}
\mathcal{G}_{IJ} \rmd \varphi^I \rmd \varphi^J &= 2 \pi R\,  \rmd \chi^2 + \frac{d-1}{(d-2)\kappa_d^2} \rmd \rho^2 - \frac{1}{2\pi R\,e_D^2} \E^{-2\rho - 2\kappa_D \alpha_D \chi} \rmd \vartheta^2, \\
\mathcal{D} &=  2\pi R\, \E^{\rho + \kappa_D \alpha_D \chi} \frac{e_D |q|\sqrt{\gamma_D(\alpha_D)}}{\kappa_D } - q \vartheta .
\end{align}
\end{subequations}
Notice that only one linear combination of the $D$-dimensional scalar modulus $\chi$ and the radion modulus $\rho$ plays an interesting dynamical role here. We can define this combination as $\varphi$ and the orthogonal combination as $\varphi^\perp$, and focus on solutions in which $\varphi^\perp$ is a constant spectator (see, e.g.,~\cite{Horowitz:1991cd}). Specifically, we take
\begin{equation}
    \varphi = \frac{1}{{\tilde \alpha}} (\rho + \kappa_D \alpha_D \chi), \quad \varphi^\perp = \frac{1}{{\tilde \alpha}} \left(\alpha_D \sqrt{\frac{d-1}{d-2}} \rho - \kappa_D \sqrt{\frac{d-2}{d-1}} \chi\right), 
\end{equation}
where 
\begin{equation}
{\tilde \alpha} = \kappa_d \alpha_d, \quad \alpha_d^2 =  \alpha_D^2 + \frac{d-2}{d-1} =  \gamma_D(\alpha_D)^{-1}.
\end{equation}
We define the $d$-dimensional axion decay constant
\begin{equation}
    f_d^2 = \frac{1}{2\pi R e_D^2}.
\end{equation}
%
%
We then have
\begin{subequations}
\begin{align}
\mathcal{G}_{IJ} \rmd \varphi^I \rmd \varphi^J &= \rmd \varphi^2 + \rmd {\varphi^\perp}^2 - f_d^2 \E^{-2\tilde{\alpha} \varphi} \rmd \vartheta^2, \label{eq:modmet}\\
\mathcal{D} &=  \E^{{\tilde \alpha} \varphi} \frac{1}{{\tilde \alpha} f_d} |q| - q \vartheta.
\label{eq:Dfunctiondilaton}
\end{align}
\end{subequations}
The gradient flow equations are then
\begin{equation}
\frac{d\varphi}{d\lambda} = - \frac{1}{f_d}|q| \E^{{\tilde \alpha} \varphi}, \qquad \frac{d\vartheta}{d\lambda} = - \frac{1}{f_d^2} \E^{2{\tilde \alpha} \varphi} q.
\end{equation}
The solutions to these equations are
\begin{align} 
\varphi(\lambda) = - \frac{1}{{\tilde \alpha}} \log \left(\Phi_0 +   \frac{1}{f_d}  |q| {\tilde{\alpha}} \lambda\right), \qquad
\vartheta(\lambda) = \vartheta_0 + \frac{ \sgn(q)}{f_d {\tilde \alpha} \left(\Phi_0 +  \frac{1}{f_d}  |q| {\tilde{\alpha}} \lambda\right)},  \label{eq:dilatongeodesics}
\end{align}
with $\Phi_0$ and $\vartheta_0$ integration constants. From~\eqref{eq:geodesic} we have that for extremal instanton solutions,
\begin{equation}
\lambda = \frac{1}{(d-2) \Omega_{d-1} r^{d-2}},
\end{equation}
where we have fixed an additive integration constant without loss of generality (since it could be absorbed into a redefinition of the constant $\Phi_0$ in~\eqref{eq:dilatongeodesics}). We then see that
\begin{equation}
\Phi_0 = \E^{-{\tilde \alpha} \varphi_\infty},
\end{equation}
where $\varphi_\infty = \varphi(r \to \infty)$ is the asymptotic value of the effective dilaton field. Matching all normalization conventions appropriately, one finds that~\eqref{eq:dilatongeodesics} precisely matches the known extremal dilatonic instanton solutions derived in~\cite{Bergshoeff:2004fq}.

From the explicit solution $\vartheta(\lambda)$ shown in~\eqref{eq:dilatongeodesics}, we compute
\begin{equation}
\Delta \vartheta = \vartheta(r \to \infty) - \vartheta(r \to 0) = \frac{ \sgn q}{f_d {\tilde \alpha} \Phi_0} = \frac{ \sgn q}{f_d {\tilde \alpha}} \E^{{\tilde \alpha} \varphi_\infty}.
\end{equation}
We then recognize $q \Delta \vartheta$ as the $\vartheta$-independent part $\mathcal{D}_\mathrm{scalar}$ of~\eqref{eq:Dfunctiondilaton}, i.e., the reduced action,
consistent with our general claim (as well as with earlier results on extremal dilatonic instantons, e.g., in~\cite{Arkani-Hamed:2007cpn}). The full action of the extremal instanton solution is 
\begin{equation} \label{eq:actionEMDextremal1}
    S = q \Delta \vartheta - q \vartheta_\infty = \frac{|q|}{f_d \tilde{\alpha}} \E^{{\tilde \alpha} \varphi_\infty} - q \vartheta_\infty.
\end{equation}
This is the same action that we would find if we started with an extremal (WGC-saturating) particle of charge $q$ and mass $m_D(\chi)$ in the $D$-dimensional theory and evaluated the action of its wrapped worldline,
\begin{equation} \label{eq:Sd}
    S_d=2\pi R\,\E^{\rho}m_D(\chi)-\iu q\theta,
\end{equation}
in the $d$-dimensional theory.

\section{Extremal black holes under dimensional reduction}
\label{sec:extremalBH}

Given $D$-dimensional extremal black holes with mass $M_D(\chi)$, we wish to understand the mass $M_d(\chi,\rho,\theta)$ of extremal black holes in the dimensionally reduced theory. (For this section we will assume $d \geq 4$, so that black holes can exist in an asymptotically Minkowski background.) The most straightforward way to proceed is to rewrite the self-force condition in terms of the square of the mass rather than the mass itself:
\begin{equation}
    \label{eq:zeroforcemasssquared}
    4 k_D M_D^4 + \mathfrak{g}^{ij} \partial_i M_D^2 \partial_j M_D^2 = 4 t^{ab} Q_a Q_b M_D^2,
\end{equation}
which is simply $4M_D^2$ times the equation~\eqref{eq:zeroforce} (with the notation changed from $M$ to $M_D$ for clarity of comparison with the $d$-dimensional case). The zero self-force condition in the compactified theory is then
\begin{align}
    4 k_d M_d^4 + G^{ij}\partial_i M_d^2 \partial_j M_d^2 + \mathfrak{f}^{ab}\partial_a M_d^2 \partial_b M_d^2 &= 4\mathsf{t}^{\alpha \beta} Q_\alpha Q_\beta M_d^2,
\end{align}
where we have used~\eqref{eq:couplingdimred} for the scalar metric terms in the dimensionally reduced theory, and the factor $\mathsf{t}^{\alpha \beta} Q_\alpha Q_\beta$ on the right-hand side is given by~\eqref{eq:QSqKKtheta}. It is straightforward to check that this equation is solved by the ansatz
\begin{equation} \label{eq:extremalBHdimred}
    M_d^2(\chi, \rho,\theta) = \E^{-\frac{2\rho}{d-2}}M_D(\chi)^2 + \E^{-2\frac{d-1}{d-2}\rho} \frac{1}{R^2} \left(n - \frac{1}{2\pi} Q_a \theta^a\right)^2.
\end{equation}
This is precisely the same form as the mass formula for a Kaluza-Klein {\em particle} with $D$-dimensional charge $q$ reduced on a circle with $n$ units of KK momentum. The replacement $n \mapsto n - \frac{1}{2\pi}Q_a\theta^a$ is a consequence of the Stueckelberg structure~\eqref{eq:Stueckelbergfieldstrength}.

The full $d$-dimensional extremal black hole solution can be constructed by starting with a $D$-dimensional solution in the form of a string with constant charge density per unit length, wrapping the string on the compactification circle, and boosting it along the circle direction. In the case of Einstein-Maxwell-dilaton theory, this is explained in detail in \S3.2.1 of~\cite{Heidenreich:2015nta}. The logic carries over to a completely general moduli dependence of the gauge kinetic terms. The second term in~\eqref{eq:extremalBHdimred} comes from the momentum along the circle direction acquired under the boost. We will omit the details here, because the mass formula~\eqref{eq:extremalBHdimred} is sufficient for our purposes.

Unlike the extremal instantons discussed previously, the $d$-dimensional extremal black holes that we consider here are ordinary Lorentzian objects that do not require analytic continuation in field space. Nonetheless, it is interesting to consider what happens to them if the axion is analytically continued to complex values. In particular, we compare the mass formula~\eqref{eq:extremalBHdimred} with the extremal instanton action~\eqref{eq:D} (or~\eqref{eq:Sd}), in the case where $\theta^a$ has both real and imaginary parts:
\begin{equation}
    \theta^a = \theta^a_0 - \iu \vartheta^a, \quad \theta^a_0, \vartheta^a \in \RR.
\end{equation}
We have
\begin{equation}
    S(Q) = 2\pi R \,\E^{\rho} M_D - Q_a \vartheta^a - \iu Q_a \theta_0^a.
\end{equation}
Since $M_d^2$ is written as a sum of squares, we can factor it:
\begin{align}
    M_d^2 &= \frac{1}{(2\pi R)^2}\E^{-2\frac{d-1}{d-2}\rho} \left[2\pi R\, \E^\rho M_D + \iu \left(2\pi n - Q_a \theta^a\right)\right] \left[2\pi R\, \E^\rho M_D - \iu \left(2\pi n - Q_a \theta^a\right)\right] \nonumber \\
    &= \frac{1}{(2\pi R)^2}\E^{-2\frac{d-1}{d-2}\rho} \left[S(Q) + 2\pi \iu n\right] \left[S(-Q) - 2\pi \iu n\right]. \label{eq:KKmassfactorization}
\end{align}
(If $\theta^a$ is real it may be tempting to rewrite $S(-Q)$ as $S(Q)^*$ and view this as a squared absolute value, but this is not useful for our analytic continuation, which is holomorphic in the sense that it gives $\theta^a$ an imaginary part but never complex conjugates it.)
The simplest case to analyze is if the real part of $\theta^a$ is zero, in which case $S(Q)$ is purely real. Then consider extremal black holes with $n = 0$, for which we have
\begin{equation} \label{eq:KKmassfactorizationnzero}
    M_d^2 = \frac{1}{(2\pi R)^2}\E^{-2\frac{d-1}{d-2}\rho} S(Q) S(-Q).
\end{equation}
Thus, if $\theta^a$ is purely imaginary, the $d$-dimensional extremal black holes with $n = 0, Q_a \neq 0$ become massless precisely when an extremal instanton action vanishes: either $S(Q) = 0$ or $S(-Q) = 0$. Now, suppose that the real part of $\frac{1}{2\pi} \theta^a_0$ is a nonzero rational vector $r^a$. Then we can consider black holes carrying both the $D$-dimensional charge $Q$ and KK charge $n$, with
\begin{equation} \label{eq:KKchargeformassless}
    n = Q_a r^a \in \mathbb{Z}.
\end{equation}
In that case, we have
\begin{equation}
    M_d^2 = \frac{1}{(2\pi R)^2}\E^{-2\frac{d-1}{d-2}\rho} \,\mathrm{Re}\,S(Q)\,\mathrm{Re}\,S(-Q).
\end{equation}
Thus, even when the axion field's asymptotic value has a nonzero real part, provided it is rational, the result remains: when the real part of the extremal instanton action vanishes, which signals a breakdown of semiclassical physics, there is also an infinite tower of extremal black holes that become massless. If the real part of $\frac{1}{2\pi} \theta^a_0$ is irrational, the result does not hold strictly, but since the rational numbers are dense in the reals, it holds at an arbitrarily nearby point in field space.



\section{The extremality horizon and the WGC}
\label{sec:catastrophe}

A consequence of the result~\eqref{eq:semiclassicalaction} is an {\em extremal instanton catastrophe}:  there is a locus in the complexified field space along which an infinite family of extremal instantons, with different charges, have zero action $S_\mathrm{full}(\phi, \vartheta) = S(\phi) - q_a \vartheta^a = 0$. Such a locus exists for every choice of direction in charge space. To see this, fix a primitive lattice vector $n_a$ in charge space and asymptotic values of the moduli fields $\phi^i$. Associated to these is a family of extremal instanton solutions, labeled by asymptotic values $\vartheta^a$ of the imaginary moduli and a charge $q$ with $q_a = q n_a$. From the form of the zero self-force condition~\eqref{eq:zeroforceinstanton} for instantons, we see that a solution with charge vector $q_a = q n_a$ (for $q \in \mathbb{Z}$) will have action $S_q(\phi)$ that is $|q|$ times the action $S_1(\phi)$ of the solution with charge vector $n_a$: $S_q(\phi) = |q| S_1(\phi)$. Fix any vector $p^a$ with $n_a p^a = s > 0$. Then consider the family of solutions with $\vartheta^a = \vartheta p^a$. A solution in this family will have $S_\mathrm{full} = 0$ at some critical $\vartheta_* = S_1(\phi)/s$. Furthermore, because of the scaling of the action with $|q|$, so will {\em infinitely many other solutions with different choices of $q$}.

The extremal instanton catastrophe is accompanied by an extremal black hole catastrophe, which follows from the results of \S\ref{sec:extremalBH}. If the axion is purely imaginary, then a tower of extremal black holes with zero Kaluza-Klein charge but nonzero charge under the gauge fields descending from $D$ dimensions become massless at precisely the same locus in complexified field space, due to~\eqref{eq:KKmassfactorizationnzero}. This also extends to the case where the asymptotic axion value has a real part, with nonzero KK charge~\eqref{eq:KKchargeformassless}. We refer to the family of $(\phi, \vartheta)$ values for which an infinite tower of extremal instantons have zero action and an infinite tower of extremal black holes have zero mass as the {\em extremality horizon}, for reasons that may become clearest with an explicit example in \S\ref{subsec:AdS2}.

The extremal instanton catastrophe implies that generic semiclassical calculations will break down badly at $\vartheta_*$, because all of the extremal instantons of different charge $q$ will make unsuppressed contributions. We might expect some other new physics to enter first, ameliorating this pathology. If there are charged particles (other than black holes) in the $D$-dimensional theory that can generate instanton effects in the $d$-dimensional theory through their wrapped worldlines~\cite{Hosotani:1983xw, Cheng:2002iz, Arkani-Hamed:2003xts, ArkaniHamed:2007gg}, these will lead to unsuppressed instanton contributions at some $\vartheta < \vartheta_*$ precisely when they satisfy the WGC in the higher-dimensional theory. If such charged particles (or multiparticle states thereof) intervene for every direction $n_a$ in charge space before the critical $\vartheta_*(n_a)$, they satisfy the convex hull condition form of the WGC~\cite{Cheung:2014vva}. Such superextremal particles allow for extremal charged black holes in the higher-dimensional theory (as well as its compactification) to discharge by Schwinger pair production. Indeed, it was recently argued in~\cite{Lin:2026ztf} that the presence of instantons satisfying the axion WGC will cause gravitational axion wormholes or extremal instantons to fragment, invalidating their semiclassical treatment.

The logic that we have sketched here is similar to that used in~\cite{Maldacena:2026jqd} to motivate the imaginary distance bound from the appearance of an infinite family of wormhole solutions of zero action along a locus in complexified field space. In that context,~\cite{DiUbaldo:2026rly} provided a sharper argument based on positivity of the gravitational path integral. Their positivity argument relies crucially on the existence of two asymptotic regions in a wormhole, so it does not generalize immediately to our setting.

We have said that semiclassical QFT calculations break down at the critical $\vartheta_*$, but to be precise we should specify an observable to compute. A natural choice is the $d$-dimensional axion potential $V(\theta)$. A careful and clear account of its analytic properties was given in~\cite{Stout:2020uaf}; we briefly summarize here. We assume that for real $\theta$, the axion potential $V(\theta)$ is periodic and real analytic, and thus has a Fourier expansion with coefficients $v_\ell = v_{-\ell}^*$. 
If we define a complexified variable $w = \exp(\iu \theta)$, then the analytic continuation of this Fourier series,
\begin{equation}
    V(w) = \sum_{\ell \in \ZZ} v_\ell w^\ell,
\end{equation}
is analytic in an annulus $1/\xi < |w| < \xi$. The size of the annulus dictates the decay rate of large-$\ell$ Fourier coefficients:
\begin{equation}
    |v_\ell| \sim \E^{-\mathcal{S} |\ell|}, \quad \text{where}\quad \mathcal{S} = \log \xi.
\end{equation}
Thus, $\mathcal{S}$ plays the role of a sort of  ``asymptotic reduced instanton action,'' albeit one read off from the full potential rather than from any particular semiclassical saddle. In our variables, the effective potential makes sense for $|\vartheta| < \mathcal{S}$. If we identify $\mathcal{S}$ with the effective reduced action per unit charge of an extremal black hole, this coincides with $|\vartheta| < \vartheta_*$.

When a charged field of mass $m$ and charge $q$ in the $D$-dimensional theory is integrated out, corrections to the $w^{\ell q}$ terms in $V(w)$ are generated from charged particle worldlines wrapped $\ell$ times on the circle. In the case of a charged scalar field, the one-loop computation gives the series~\cite{Stout:2020uaf}
\begin{equation} \label{eq:Casimirloop}
    V_{m,q}(\theta) = -\frac{4}{(2\pi)^{D}} \left(\frac{m}{R}\right)^{D/2} R \sum_{\ell \in \mathbb{N}} \frac{K_{D/2}(2\pi \ell m R) \cos(q \ell\theta)}{\ell^{D/2}}.
\end{equation}
(The $\ell = 0$ term is divergent but independent of $\theta$, and irrelevant to our discussion. We have also taken $\rho = 0$ here for simplicity of notation.)
The large argument asymptotics of the Bessel function then tell us that, if this series dominates the $\theta$ potential, we have asymptotic reduced instanton action $\mathcal{S} = 2\pi m R/|q|$. The general analyticity results then tell us that $V(\vartheta)$ becomes nonanalytic at $|\vartheta| = \vartheta_c = 2\pi m R/|q|$, which is smaller than $\vartheta_*$ when the charged particles are superextremal. However, although $V(\vartheta)$ is not analytic beyond this value of $\vartheta$, it also does not diverge. In particular, when $D$ is odd, the expression~\eqref{eq:Casimirloop} can be expressed as a finite sum of polylogarithms $\mathrm{Li}_k(\E^{-\mathcal{S}}w)$ with $k \geq (D+1)/2$. This polylogarithm function has a branch cut at $w = \E^{\mathcal{S}}$, i.e., at $\vartheta = 2\pi m R/|q|$: it remains finite there, but derivatives of order $\lceil k-1 \rceil$ or higher diverge. This shows that there is a singularity in complexified field space arising from superextremal particles. In fact, we can be precise about the origin of this singularity. The tower of KK modes of the charged particle in $d$ dimensions has mass  spectrum
\begin{equation}
    m_n^2 = m^2 + \frac{1}{R^2} \left(n - q\frac{\theta}{2\pi}\right)^2.
\end{equation}
This is precisely the same Kaluza-Klein mass formula~\eqref{eq:extremalBHdimred} that applies to extremal black holes (here with $\rho = 0$ and focusing on a single charge direction for clarity). 
Taking $n = 0$, we see that $m_0^2 = 0$ when $\theta = \pm 2\pi\iu  m R/|q|$, i.e., at the same critical value $|\vartheta| = \vartheta_c = \mathcal{S}$ that $V(\vartheta)$ becomes nonanalytic, precisely as in~\eqref{eq:KKmassfactorizationnzero}. The breakdown of the instanton expansion coincides with a single mode becoming massless as a function of the complexified scalar fields, and the singularity in $V(\theta)$ is exactly that associated with integrating out a massless particle. When extrapolating further into scalar field space, this mode becomes tachyonic. Superextremal particles in the $D$-dimensional theory, then, lead to a breakdown of effective field theory at $\vartheta_c$, but not to a breakdown of local quantum field theory altogether. An interesting question is whether the extremal instanton catastrophe is a similar singularity, or a more severe one. To assess this, we would need to carry out a semiclassical calculation of $V(\theta)$ induced by extremal black hole saddles, including the functional determinant prefactor (and possible entropy factors). The extremal black hole catastrophe already implies that local quantum field theory breaks down at $\vartheta_*$, due to the infinite tower of black hole states of different charge becoming massless. We might expect that this applies not only to black holes, but to a tower of lighter states below the Planck scale; in \S\ref{subsec:TypeIIB} and \S\ref{subsec:TypeIIA}, we will see some support for this in explicit UV-complete examples. What remains unclear is whether this breakdown of local QFT leads to a pathology in the computation of $V(\theta)$ that must be cured by the existence of additional, superextremal instantons, which would provide a sharp argument for the WGC with general moduli dependence. Understanding this is a high priority for future work. 

A case of interest is the marginal one, when the extremal instantons saturate a BPS bound, as is common in supersymmetric theories. Up to this point, all of our results have involved only bosonic fields, but for this case we must specify whether we consider periodic or antiperiodic boundary conditions on the compactification circle. Periodic boundary conditions preserve supersymmetry, in which case we have BPS instantons with fermion zero modes. These zero modes ensure that the unsuppressed instantons at $\vartheta = \vartheta_*$ do not contribute to the axion potential $V(\theta)$. More general quantities, however, may diverge at $\vartheta_*$. In this special supersymmetric case, we do not need to require strictly superextremal particles. On the other hand, antiperiodic boundary conditions break supersymmetry, and could be interpreted as a thermal calculation in the higher-dimensional theory. There are no more BPS instantons in this limit. Instead, higher-derivative and loop corrections will move the extremal instanton action away from the value computed in the supersymmetric limit. We expect that these corrections go in the direction of making the extremal instantons of finite charge superextremal, analogously to the discussion for non-BPS black holes in~\cite{Kats:2006xp} and later work (e.g.,~\cite{Cheung:2018cwt, Charles:2019qqt, Loges:2019jzs, Cremonini:2019wdk, Arkani-Hamed:2021ajd}). This makes it consistent to conjecture that the WGC will only be saturated exactly when the extremality bound coincides with the BPS bound, and will be a strict inequality in the nonsupersymmetric case~\cite{Ooguri:2016pdq}. In this case, we still expect that light BPS particles (rather than just semiclassical black holes) exist in the $D$-dimensional theory. The associated {\em instantons} will receive corrections and become strictly superextremal in the $d$-dimensional theory.

Finally, we note that the dimensional reduction case in \S\ref{subsec:reduction} supplies just a few ingredients beyond the general case in \S\ref{subsec:extremalinstantongeneral}: the function $\mathcal{D}$ exists (determined by the $D$-dimensional fake superpotential), $\mathcal{D}_\mathrm{scalar}(r \to 0) = 0$ (from~\eqref{eq:dSdlambdabetter}), and the gradient flow is well-defined for all $r$.  This means that our logic can be interpreted as an argument for the {\em axion} WGC in any $d$-dimensional theory where the extremal instanton solutions exist and have these properties. This is complementary to the wormhole arguments for the axion WGC in~\cite{DiUbaldo:2026rly, Maldacena:2026jqd}, since not every axion theory has wormhole solutions.   

\subsection{A chemical potential interpretation?}

In this subsection we offer some tentative comments on a potential thermodynamic interpretation of the extremal instanton catastrophe, but also some cautionary remarks about difficulties with this interpretation.

The Euclidean path integral for a $D$-dimensional theory compactified on a circle with antiperiodic boundary conditions for fermions can also be thought of as a computation of the partition function of the theory at inverse temperature $\beta = 2\pi R$, with the circle direction now interpreted as Euclidean time $\tau \cong \tau + \beta$. In this context, there is a natural interpretation of an imaginary value of the axion in the $(D-1)$-dimensional theory, as a (real) chemical potential $\mu$:
\begin{equation}
    \mu = \iu A_\tau.
\end{equation}
The factor of $\iu$ arises from Wick rotation of the time component $A_t$ of the gauge field. In this context, the imaginary axion is
\begin{equation}
    \vartheta = \iu \oint A_\tau \rmd\tau = \beta \mu,
\end{equation}
and the action for a wrapped worldline of a particle of mass $m$ and charge $q$ has the interpretation of a Boltzmann factor
\begin{equation}
    \E^{-S + \iu q \theta} = \E^{-\beta m + q\vartheta} = \E^{-\beta(m - q\mu)},
\end{equation}
which is just what the partition function sums over in the grand canonical ensemble at temperature $\beta^{-1}$ and chemical potential $\mu$. 

It is then tempting to frame the extremal instanton catastrophe as follows: there is a critical chemical potential $\mu_* = (m/q)_\mathrm{ext}$, the mass-to-charge ratio of an extremal black hole, at which infinitely many terms in the grand canonical partition function $Z(\beta, \mu)$ are unsuppressed, and the partition function diverges. If superextremal particles exist, the extremal black holes are unstable, and this computation of the partition function is incorrect, preventing $Z(\beta, \mu)$ from diverging. As we have discussed above, in this case there is a smaller $\mu = \mu_c$ at which $Z(\beta, \mu_c)$ becomes nonanalytic, signaling a phase transition, but it does not diverge there.

Complicating this interpretation are several difficulties. One is that flat space quantum gravity is known to be unstable at finite temperature~\cite{Gross:1982cv}. Another possible concern is that in the standard interpretation of $Z(\beta, \mu)$ for Euclidean Reissner-Nordstr\"om black holes, we require that the Euclidean solution is regular, which imposes a constraint on $\beta$ for a black hole of given mass and charge (determining the Hawking temperature of the black hole). We have not imposed such a constraint. Indeed, in the extremal case, where the horizon is infinitely far away in the Euclidean solution, it has been argued that the constraint is not necessary~\cite{Hawking:1994ii, Teitelboim:1994az}.

These subtleties highlight questions that must be faced if we wish to quantify precisely how instanton saddles affect the potential $V(\theta)$. One question is whether the contributon of extremal instantons is enhanced by an entropy factor. In cases where the extremal black holes in $D$ dimensions have zero horizon area, as in Einstein-Maxwell-dilaton theory at $\alpha_D > 0$, this is not relevant, but for Einstein-Maxwell theory in $D$ dimensions or other theories with extremal black holes of finite horizon area, it is. The interpretation of~\cite{Hawking:1994ii, Teitelboim:1994az} attaches zero entropy to the extremal case, discontinuously from the subextremal case, but it is not obvious that this is the correct prescription when computing $V(\theta)$. Another question to consider is whether the cigar saddles that are the standard Euclidean continuation of subextremal black holes should contribute to the axion potential or not. There is no obvious reason to exclude them from the computation on the thermal circle. On the other hand, such saddles (at least in the Reissner-Nordstr\"om case) may be topologically forbidden in a calculation with periodic fermion boundary conditions on the circle~\cite{Witten:1981gj}, suggesting that this choice---with no corresponding thermal interpretation---may be the more natural setting to investigate the WGC. 

It would be interesting to study these interpretational questions more thoroughly by moving to AdS quantum gravity, where $Z(\beta, \mu)$ may be viewed as the grand canonical partition function of a standard quantum system on the boundary. On the other hand, we expect the large-charge asymptotics of the extremal instanton solutions to be qualitatively different in the AdS context (because large extremal black holes in AdS differ from small ones), so it may be difficult to extrapolate conclusions drawn there to the flat-space limit.

\section{Boundaries of complexified moduli space}
\label{sec:boundaries}

\subsection{The \texorpdfstring{AdS$_2$}{AdS2} field space for Einstein-Maxwell-dilaton on a circle}
\label{subsec:AdS2}

In~\S\ref{subsec:EinsteinMaxwelldilaton} we discussed extremal instanton solutions for Einstein-Maxwell-dilaton theory compactified on a circle. Here we will take a closer look at the geometry of the complexified field space. 

It is useful to define
\be
Z = \exp\left( \tilde \alpha \varphi \right)\,,~~~~T = {\tilde \alpha } f_d \vartheta\,,~~~~ L = \frac{1}{\tilde \alpha}\,.
\ee
With these definitions, the moduli space metric \eqref{eq:modmet} becomes
\be
\mathcal{G}_{IJ} \rmd \varphi^I \rmd \varphi^J = \frac{L^2}{Z^2} ( \rmd Z^2 - \rmd T^2) + \rmd {\varphi^\perp}^2\,.
\ee
Ignoring the $\varphi^\perp$ term, this is simply the metric for AdS$_2$ in Poincar\'e coordinates. In these coordinates, the solution \eqref{eq:dilatongeodesics} takes the form
\begin{align} 
Z(\lambda) =  \frac{1}{\Phi_0 +   \frac{1}{f_d}  |q| {\tilde{\alpha}} \lambda} \,,~~~~
T(\lambda) = T_0 + \frac{ \sgn(q)}{ \Phi_0 +   \frac{1}{f_d}  |q| {\tilde{\alpha}} \lambda}\,,
\label{eq:Poincaregeodesics}
\end{align}
where $\Phi_0 = 1/Z_{\infty}$. In other words, the solutions correspond to the null rays
\begin{equation} \label{eq:extremalinstantonZT}
    T - \sgn(q) Z = T_0.
\end{equation}
The action~\eqref{eq:actionEMDextremal1} of the extremal instanton solution can also be written simply in terms of the $Z$ and $T$ coordinates:
\begin{equation}
    S = q \Delta \vartheta - q \vartheta_\infty = \frac{|q|}{f_d \tilde{\alpha}} \left(Z_\infty - \sgn(q) T_\infty\right). \label{e.signS}
\end{equation}
Comparing to~\eqref{eq:extremalinstantonZT}, it is clear that this action is invariant along the extremal instanton trajectory. The action goes to zero, and extremal black holes become massless, along the locus $Z = \pm T$, which we refer to as the extremality horizon. If the asymptotic field values $(T_\infty, Z_\infty)$ lie on the extremality horizon, then the entire extremal instanton solution will remain on the extremality horizon, with $(T, Z) \to (0,0)$ as $r \to 0$. Asymptotic field values on the extremality horizon lead to the extremal instanton catastrophe discussed above.

This theory has a Kaluza-Klein U(1) gauge field with field strength $H_{\mu \nu}$ and $d$-dimensional kinetic term
\begin{equation}
-\int d^d x\sqrt{-g} \frac{1}{4 e_\mathrm{KK}(\rho)^2} H_{\mu \nu}H^{\mu \nu},
\end{equation}
where the radion-dependent gauge coupling is
\begin{equation}
    e_\mathrm{KK}(\rho) = \sqrt{2}\,m_\mathrm{KK}(\rho) \kappa_d = \frac{\sqrt{2}}{R} \kappa_d \,\E^{-\frac{d-1}{d-2} \rho} = \frac{\sqrt{2}}{R} \kappa_d \,Z^{-1/\alpha_d^2}\, \E^{-\sqrt{\frac{d-1}{d-2}} \frac{\alpha_D}{\alpha_d} \kappa_d \varphi^\perp}.
\end{equation}
From this expression we see that, at fixed $\varphi^\perp$, the Poincar\'e horizon at $Z \to \infty$ is a {\em physical} boundary of the field space (not just a coordinate boundary, as in pure AdS$_2$ geometry). The gauge coupling goes to zero there, the kinetic term of the Kaluza-Klein gauge field has infinite coefficient, and an infinite tower of Kaluza-Klein gravitons of charge $q$ and mass $q\,m_\mathrm{KK}(\rho)$ become massless. This is the characteristic behavior associated with infinite-distance limits in field space, as codified by the Distance Conjecture~\cite{Ooguri:2006in}. The novelty here is that this behavior continues to hold as we turn on the imaginary axion $T$, so the Distance Conjecture behavior holds not only at the infinite-distance point but on a null surface in the complexified field space where $Z \to \infty$ with $T \pm Z$ finite.

\begin{figure}[ht]
		\centering
\includegraphics[width=0.5\textwidth]{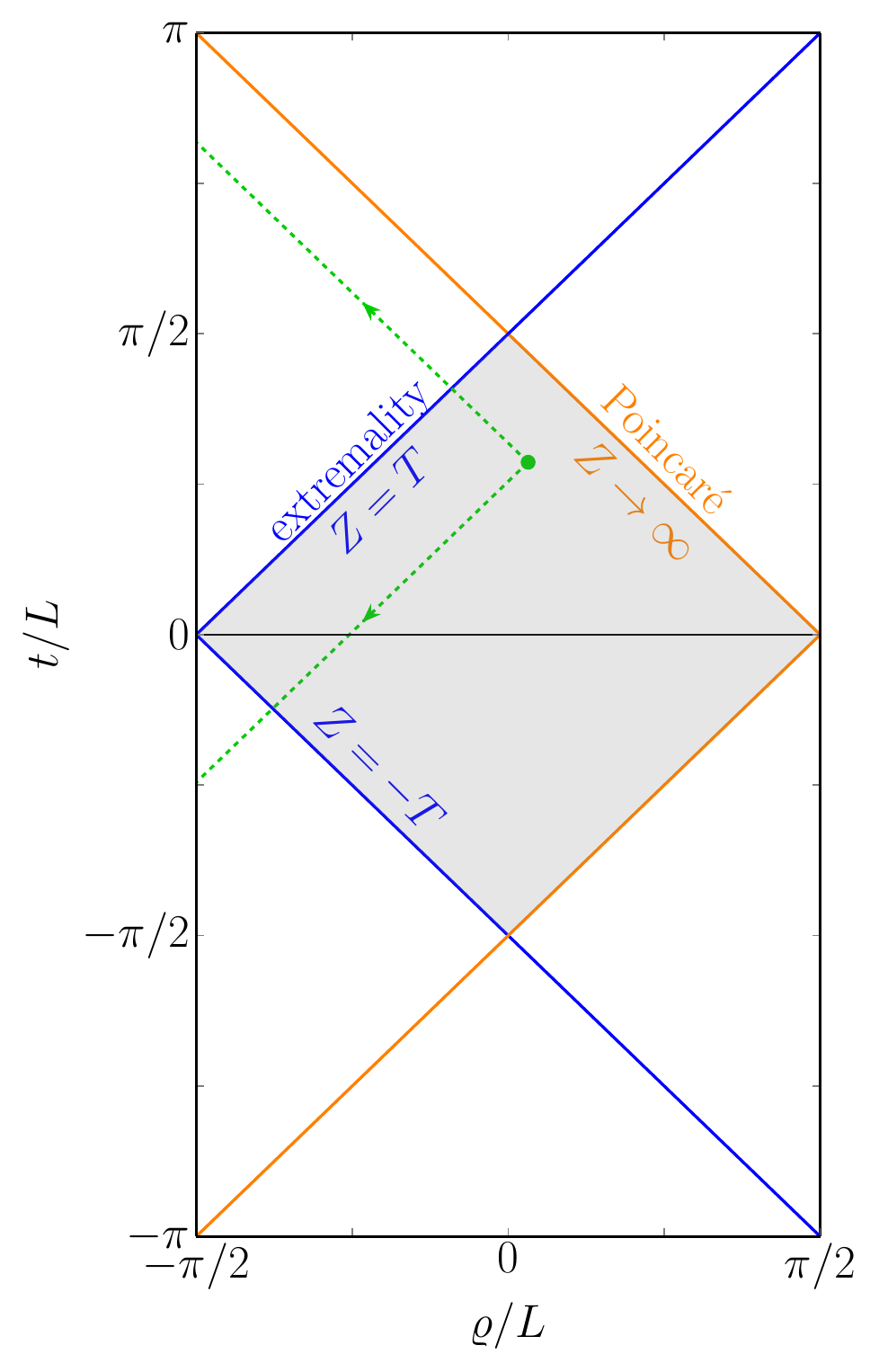}
		\caption{Penrose diagram of the AdS$_2$ field space. The horizontal direction is the $\varrho$ direction, and the vertical direction is the $t$ direction. Kaluza-Klein gravitons become massless at the Poincar\'e horizon (depicted in orange), while extremal instantons have zero action and extremal black holes have zero mass along the extremality horizon (depicted in blue). These horizons bound a causal diamond (shaded grey). The green dashed lines represent extremal instanton solutions, with asymptotic field values specified by the green dot, and different signs for the instanton charge.}
		\label{fig-ads2}
\end{figure}

We can gain more insight by considering global coordinates on AdS$_2$,
\begin{subequations}
\begin{align}
  \varrho = & L \arctan \left( \frac{Z + T}{L} \right) + L \arctan \left( \frac{Z
  - T}{L} \right) - \frac{\pi L}{2}, \nonumber\\
  t = & L \arctan \left( \frac{Z + T}{L} \right) - L \arctan \left( \frac{Z -
  T}{L} \right), 
\end{align}
\end{subequations}
with metric
\begin{equation}
  d s^2 = \sec^2 \left( \frac{\varrho}{L} \right)  [- d t^2 + d
  \varrho^2] .
\end{equation}
The coordinate $\varrho$ runs from $-\pi L/2$ to $+\pi L/2$, while $t$ runs from $-\infty$ to $+\infty$. In these coordinates, the extremality horizon where extremal black holes become massless and the Poincar\'e horizon where the Kaluza-Klein graviton tower becomes massless take on a nicely symmetric form:
\begin{subequations}
\begin{alignat}{4}
    T = \pm Z\quad & \text{corresponds to}\quad & t = \pm \left(\varrho + \frac{\pi L}{2}\right) && \quad\text{(extremality)}, \\
    Z\rightarrow \infty, \ T\pm Z\ \text{finite}\quad & \text{corresponds to}\quad & t = \pm \left(\varrho - \frac{\pi L}{2}\right) && \quad\text{(Poincar\'e)}.
\end{alignat}
\end{subequations}
Figure~\ref{fig-ads2} depicts the AdS$_2$ field space in global coordinates. The orange lines show the past and future Poincar\'e horizons, with the Poincar\'e patch the region to the left. The extremality horizons are shown in blue. The extremality horizons and Poincar\'e horizons together bound a causal diamond, which is shaded in grey. This region is the causal development of the $t = 0$ surface in global coordinates:
\begin{equation}
    |t| + |\varrho| < \frac{\pi L}{2}.
\end{equation}
The boundaries are set by the spacetime paths of null signals going to and from $(\varrho, t) = \left(\pm \frac{\pi L}{2}, 0\right)$. The figure also shows two examples of extremal instanton trajectories (in green) beginning at a point in the interior of the causal diamond and following null geodesics toward the boundary at $\varrho \to -\frac{\pi L}{2}$. 

\begin{figure}[ht]
		\centering
\includegraphics[width=0.4\textwidth]{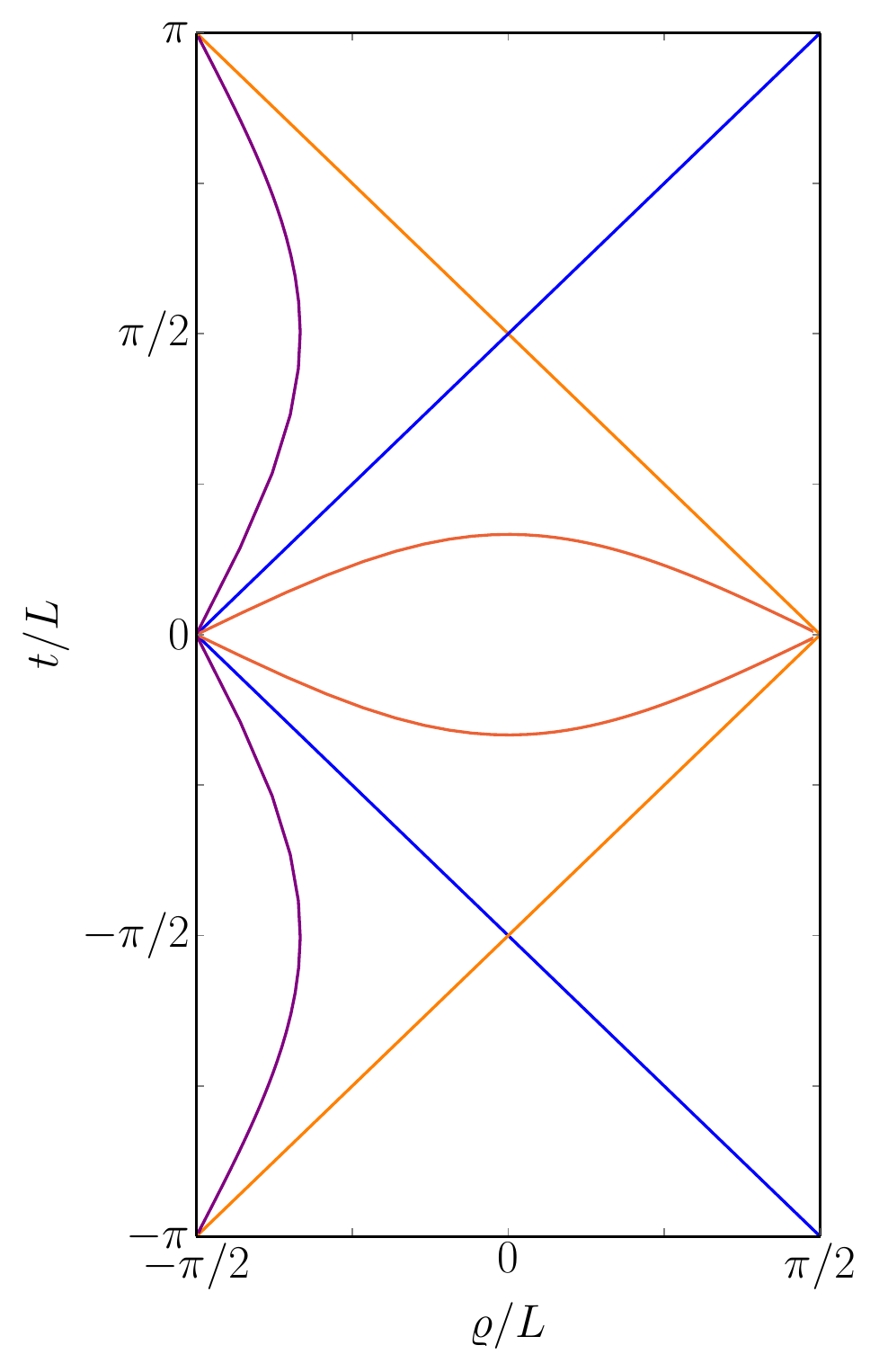}
		\caption{Visualization of where charged particles become massless and corresponding instanton effects become unsuppressed in AdS$_2$ field space. As in Figure \ref{fig-ads2}, the Poincar\'e horizon is in orange and the extremality horizon in blue. The mass and instanton action for a superextremal particle (with constant $\zeta = 2$) are zero along the red curve, which lies within the central causal diamond. The mass and instanton action for a subextremal particle (with constant $\zeta = 1/2$) are zero along the purple curve, which lies outside the central causal diamond.}
		\label{fig-ads2-subsuperextremal}
\end{figure}

Let us consider a particle in the $D$-dimensional theory with charge-to-mass ratio $|q|/m$ equal to $\zeta$ times that of an extremal black hole:
\be
\zeta \equiv \frac{|q|}{m} \cdot \left.\frac{M}{|Q|}\right|_\text{ext.~BH}\,.
\ee
Such a particle becomes massless, and has an instanton action that becomes unsuppressed, along the contours $T = \pm Z/\zeta$. In general, $\zeta(Z, \varphi^\perp)$ is a function on scalar moduli space. For any fixed $(Z, \varphi^\perp)$ for which $\zeta  > 1$, corresponding to a superextremal particle, the critical $T$ at which a mode of the field becomes massless and the instanton becomes unsuppressed lies within the causal diamond. Similarly, when $\zeta(Z, \varphi^\perp) < 1$, corresponding to a subextremal particle, the critical $T$ is outside the causal diamond. The simplest case to consider is when the particle's mass has the same moduli dependence as an extremal black hole's mass, so that we can treat $\zeta$ as constant. We show some examples of the contours along which the actions of such particles become unsuppressed in Figure \ref{fig-ads2-subsuperextremal}. The extremality horizon is the case $\zeta = 1$. This visualization matches the intuitive expectation that, if we start from the real slice of field space at $t = 0$ and move in the imaginary axion direction, the effects of superextremal particles become important before those of extremal ones.

This picture is suggestive of a more general one. We expect that, at infinite-distance boundaries of (real) moduli spaces in quantum gravity, local quantum field theory breaks down due to an infinite tower of modes that become light~\cite{Ooguri:2006in}. In a complexified moduli space, there are points which are separated from an infinite-distance boundary by a null geodesic, and thus sit at zero proper distance from the boundary. Such points---despite being at {\em finite} distance from points in the interior of the real moduli space---may inherit a breakdown of quantum field theory from their infinite-distance neighbors. Our analysis of extremal black holes suggests that this is true. A more general conjecture, then, is that in a complexified field space with a holomorphic metric, local quantum field theory must break down at or before a surface ruled by null geodesics that end on the boundary of the real slice of field space.

\subsection{Timelike geodesics and the imaginary distance bound} \label{subsec:IDB}

\begin{figure}[ht]
		\centering
\includegraphics[width=0.4\textwidth]{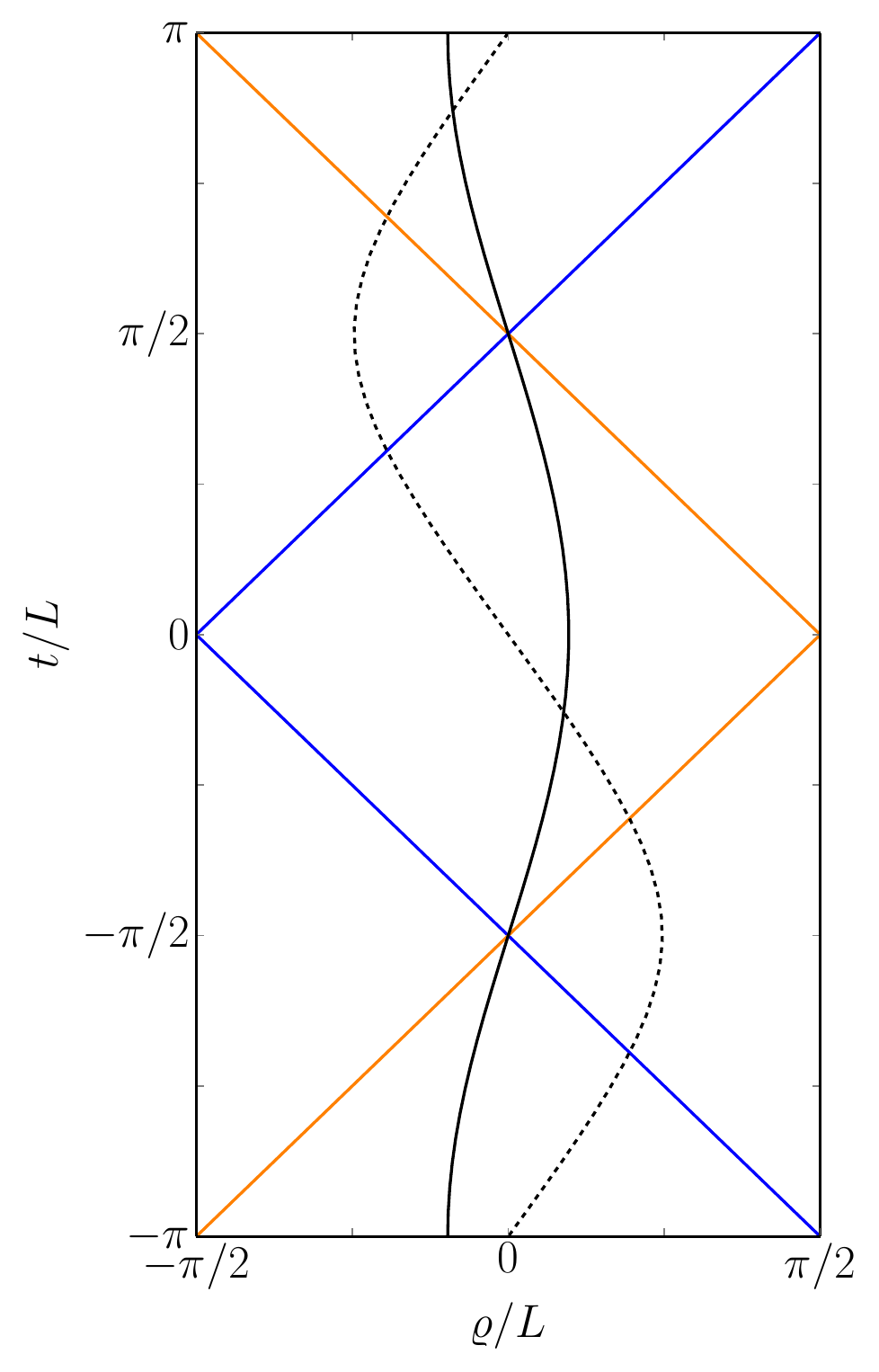}
		\caption{Examples of timelike geodesics in the AdS$_2$ field space. The solid black curve is a timelike geodesic that is symmetric under $t \mapsto -t$, passing through the top and bottom corners of the central causal diamond. The dashed black curve is a more generic timelike geodesic. As in Figure \ref{fig-ads2}, the Poincar\'e horizon is in orange and the extremality horizon in blue.}
		\label{fig-ads2-geodesics}
\end{figure}

General geodesics in AdS$_2$ take the form
\begin{equation}
    Z^2 - (T - T_0)^2 = k
\end{equation}
(together with vertical lines of constant $T$).
These are hyperbolas translated by an arbitrary amount
in the $T$ direction, where $k > 0$, $k = 0$, and $k < 0$ give timelike, null,
and spacelike geodesics, and in the latter two cases we have to
choose one of two branches. This is the analytic continuation of the familiar statement that geodesics in the Poincar\'e upper half plane model of hyperbolic space are semicircles of arbitrary radius centered on the real axis. In terms of proper time $\tau$, the timelike geodesics may be written as
\begin{equation}
  T = T_0 + Z_0 \tan \left( \frac{\tau}{L} \right), \qquad Z = Z_0 \sec \left(
  \frac{\tau}{L} \right) .
\end{equation}
Regardless of $T_0$, $Z_0$, the proper time elapsed along
the geodesic as it passes through the Poincar{\'e} patch is exactly $\pi L$. In this sense, the diameter of the timelike region is
\begin{equation} \label{eq:timelikediameter}
    D = \pi L = \frac{\pi}{\kappa_d} \left(\frac{d-2}{d-1} + \alpha_D^2\right)^{-1/2}.
\end{equation}
However, there is no upper bound on the length of an arbitrary
timelike path (not required to be a geodesic) through the Poincar{\'e} patch. In particular, the path $Z = Z_0$ from $T = - \infty$ to $T = + \infty$ is timelike and has infinite length.

The recently proposed imaginary distance bound (IDB)~\cite{DiUbaldo:2026rly, Maldacena:2026jqd} states that any timelike geodesic can traverse at most a critical imaginary distance
\begin{equation} \label{eq:IDBbound}
   D_* = \frac{\pi}{\kappa_d} \sqrt{\frac{d-1}{d-2}}
\end{equation}
in field space before the effective theory breaks down. Comparing to~\eqref{eq:timelikediameter}, we see that 
\begin{equation}
    D_* \geq D,
\end{equation}
with equality only in the case $\alpha_D = 0$ of Einstein-Maxwell theory in $D$ dimensions.

Examples of timelike geodesics are shown in Figure \ref{fig-ads2-geodesics}. The solid geodesic passes through the top and bottom corners of the causal diamond, where the extremality horizon and the Poincar\'e horizon meet. The dashed geodesic crosses the extremality horizon once inside the Poincar\'e horizon, and once outside it. This is the generic behavior of timelike geodesics.

Because any timelike geodesic crosses the Poincar\'e horizon at or before a distance $D_*$ is traversed, and because the Poincar\'e horizon is a physical boundary where a tower of Kaluza-Klein gravitons becomes light, there is no need to invoke additional new physics to satisfy the IDB. In~\cite{Maldacena:2026jqd}, only the case $\alpha_D = 0$ was considered, and it was asserted that the distance from the real slice $t = 0$ to the Poincar\'e horizon and to the extremality horizon are both $D_*/2$. This is true when $\alpha_D = 0$ for timelike geodesics that are symmetric under $t \mapsto -t$, such as the solid line in our figure, but not for generic ones. This implies that there are (marginally) wormhole solutions in the $d$-dimensional theory, but the asymptotic region is decompactified. For $\alpha_D > 0$, there are simply no wormhole solutions at all. Thus, we do not see any straightforward relationship between the IDB in the $d$-dimensional theory and the WGC in the $D$-dimensional theory or the extremal instanton catastrophe that we have discussed.

\subsection{Comparison 1: the Type IIB moduli space}
\label{subsec:TypeIIB}

The marked moduli space of 10d Type IIB superstring theory, with the axion $C_0$ analytically continued to imaginary values, also has the geometry AdS$_2$. This serves as a useful point of comparison (also discussed in~\cite{DiUbaldo:2026rly,Maldacena:2026jqd}). The identification of the $(Z,T)$ coordinates is then
\begin{equation}
Z = \frac{1}{g_s}, \quad T = -\iu C_0.
\end{equation}
In this example, the Poincar\'e horizon depicted in Figure~\ref{fig-ads2} now is the line at which $g_s \to 0$. It is not a decompactification limit, but it is still a physical boundary of the field space. Again, a gauge kinetic term goes to zero there, and an infinite tower of states become light. These are the oscillator modes of the fundamental F1 string, whose tension goes to zero (in Planck units) at the Poincar\'e horizon. In the same limit, the D5 brane becomes tensionless in Planck units. Along the extremality horizon $T = \pm Z$, the action of a D-instanton (also known as a D($-1$) brane) goes to zero, providing the analogue of the extremal instantons. This is also the locus where the D1 brane and NS5 brane tensions go to zero in Planck units, so there is a tower of massive modes becoming light at the extremality horizon. S-duality exchanges the extremality and Poincar\'e horizons, so there is also a family of $(0,1)$ instantons that have zero action along the Poincar\'e horizon. We see that in the Type IIB superstring theory, the extremality horizon, like the Poincar\'e horizon, is a true physical boundary of field space, at which local quantum field theory breaks down.

There is more that one could say about this example: for example, by turning on a real component to $C_0$, one can find horizons at which general $(p,q)$ strings become massless (along the lines discussed in \S\ref{sec:extremalBH}), and explore the full SL(2,$\ZZ$) duality. We will leave such details to future explorations of complexified moduli spaces in string theory.

\subsection{Comparison 2: the moduli space of Type IIA on a circle}
\label{subsec:TypeIIA}

A second comparison, more directly analogous to the case of interest in \S\ref{subsec:AdS2}, begins with Type IIA superstring theory in 10d, which has an ordinary 1-form gauge field $C_1$, and dimensionally reduces on a circle to 9d. Of course, this theory is also T-dual to Type IIB superstring theory on a circle.

The 10d theory is an example of Einstein-Maxwell-dilaton theory, with $\alpha_D = \sqrt{9/8}$. Extremal instantons are associated with wrapped worldlines of extremal black holes charged under $C_1$, but continue all the way down to small charge, where they should be thought of as wrapped D0 branes. The mass of an (unwrapped) D0 brane vanishes along the extremality horizon $T = \pm Z$, so, like the Poincar\'e horizon, this is a true physical boundary of field space where local QFT breaks down entirely. The tower of D0s becomes massless at the $T = 0, Z \to 0$ infinite-distance boundary of real field space, as required by the Distance Conjecture, and the corresponding breakdown of local QFT extends outward along the null rays of the extremality horizon. A further useful perspective on this follows from viewing Type IIA as a circle reduction of 11d M-theory. In that case, the extremality horizon is the boundary associated with decompactification of the M-theory circle. Viewing the 9d theory as a torus reduction of 11d M-theory, the extremality and Poincar\'e horizons are exchanged by an SL(2,$\ZZ$) duality of the torus. 

As with the 10d Type IIB case, this UV-complete example supports the notion that the boundaries of complexified field space associated with null geodesics that end on the infinite-distance boundaries of real field space are physical boundaries associated with an infinite tower of states becoming massless.

\subsection{Multi-axion continuation and de Sitter moduli space}

It is interesting to analytically continue several axions simultaneously, as the continued moduli furnish multiple timelike directions in field space. As we will explain in this subsection, we will consider a simple generalization of the dilaton-axion example considered in subsection \ref{subsec:AdS2}, and we will find that the analytically continued axion-saxion space can be interpreted as de Sitter space, with the accessible field space being the static patch.

Consider the following multi-axion theory with a single saxion, where the axion-decay constants of all of the axions $\theta_i$ are the same exponential function of the saxion $\phi$. That is, let the real-space metric for this theory be
\begin{align}
ds^2=d\phi^2+\E^{-2\alpha\phi}\left(d\theta_1^2+d\theta_2^2+\dots+d\theta_{n-1}^2\right).
\end{align}
Here we have taken the fields to be dimensionless, with to be $\phi$ identified with $\kappa \chi$ in canonical normalization.
Consider continuing all of the axions to $\theta_i\rightarrow -\iu \vartheta_i$. Then the metric is
\begin{align}
    ds^2=d\phi^2-\E^{-2\alpha\phi}\left(d\vartheta_1^2+d\vartheta_2^2+\dots+d\vartheta_{n-1}^2\right)=-ds^2_\text{dS$_n$},
\end{align}
where $ds^2_\text{dS$_n$}$ is the metric for $n$-dimensional de Sitter space in planar coordinates~\cite{Spradlin:2001pw},
\begin{align}
    ds^2_\text{dS$_n$}=\frac{L^2}{T^2}\left(-dT^2+d\vec Z^2\right),\quad \text{where $L=1/\alpha$, $T=\E^{\alpha \phi}$ and $Z_i=\alpha \vartheta_i$.}
\end{align}
Notice that the roles of $T$ and $Z$ have been swapped here, relative to \S\ref{subsec:AdS2}, to accord with the intuition that $T$ refers to a timelike direction.

Suppose that this theory comes from the circle reduction of Einstein-Maxwell-dilaton theory with multiple gauge fields with the same dilatonic coupling. Then, in the lower dimensional theory, there are the following particles:
\begin{itemize}
    \item \textbf{Black holes} of charge $q$ with masses
    \begin{align}
        m_\text{BH}^2(q)\sim q^2\left(T^2-(\hat q\cdot \vec Z)^2\right)\sim \mathcal S(q)\mathcal S(-q)
    \end{align}
    where
    \begin{align}
        \mathcal S(q)\sim |q|\left(T-\hat q\cdot \vec Z\right),
    \end{align}
    generalizing \eqref{e.signS}.
    \item \textbf{KK-modes} with masses
    \begin{align}
        m_\text{KK}\sim T^{-1/\alpha^2}.
    \end{align}
\end{itemize}

The region of complex field space is bounded by the regions where these masses go to zero. These boundaries are ``extremal horizons'' where $\mathcal S(q)$ goes to zero, or at the KK-horizon where $m_\text{KK}$ goes to zero:
\begin{alignat}{3}
    \text{Extremal horizon:}\qquad&& T&= |\vec Z|,\\
    \text{Decompactification horizon:}\qquad&&T&\rightarrow \infty .
\end{alignat}

We next analyze these boundaries with a Penrose diagram. Defining $Z=|{\vec Z}|$, consider the global coordinates for dS$_n$,
\begin{subequations}
\begin{align}
  t = & L \arctan \left( \frac{Z + T}{L} \right) - L \arctan \left( \frac{Z
  - T}{L} \right) ,\\
  \varrho = & L \arctan \left( \frac{Z + T}{L} \right) + L \arctan \left( \frac{Z -
  T}{L} \right),
\end{align}
\end{subequations}
where henceforth we are ignoring angular coordinates (which control the direction of $\hat Z$). 

\begin{figure}[ht]
		\centering
\includegraphics[width=0.5\textwidth]{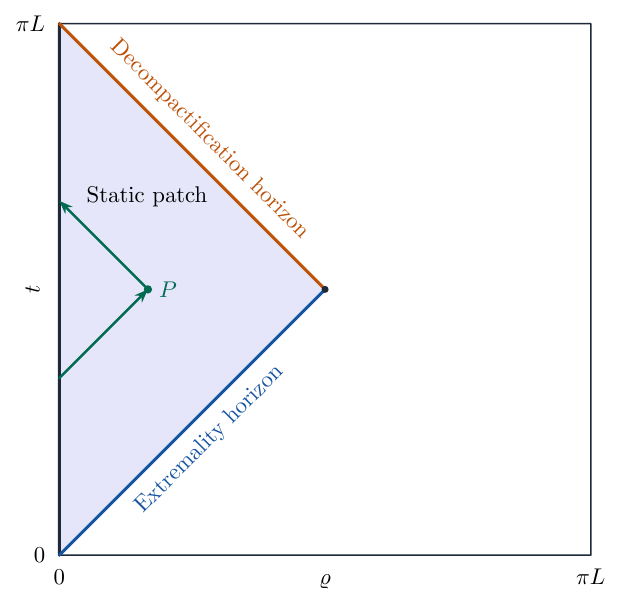}
		\caption{The horizons of the dS$_n$ space. The set of points accessible by analytic continuation are those in the shaded static patch of the $(\varrho=0)$-axis. That is, it is the set of points $P$ where a message can be sent from, and also received by, the $(\varrho=0)$-axis. The extremal and decompactification horizons respectively occur at $t=\varrho$ and at $t+\varrho=\pi L$, blocking continuation outside of the static patch. }
		\label{f_ds2}
\end{figure}

The non-angular part of the metric is
\begin{align}
     ds^2=\csc^2\left(\frac t L\right)[-dt^2+d\varrho^2].
\end{align}
The time coordinate $t$ runs from $0$ to $\pi L$, while the spatial coordinate $\varrho$ runs from 0 to $\pi L$.

The boundaries of field space occur at
\begin{alignat}{3}
    \text{Extremality horizon:}\qquad&&  t &= 
  \varrho,\\
    \text{Decompactification horizon:}\qquad&&t+\varrho  &=\pi L.
\end{alignat}
Interestingly, the allowed region for continuation is precisely the \emph{static patch} of the real axis. That is, it is the set of points $P$ where messages can be sent to, and received by, the real axis $t$. See Figure \ref{f_ds2}.

\subsection{Generalized dilatons and multiple \texorpdfstring{AdS$_2$}{AdS2} factors} \label{subsec:genEMDmoduligeometry}

We now consider the imaginary-axion moduli space of the generalized Einstein-Maxwell-dilaton theory discussed in~\S\ref{subsec:genEMD}. This will allow us to consider a class of string-motivated examples where there are  multiple real moduli and multiple imaginary axions at the same time.

After dimensional reduction, the moduli space metric becomes:
\begin{equation}
  d s^2 = \frac{d - 1}{(d - 2) \kappa_d^2} d \rho^2 + 2 \pi R\, d
  \vec{\chi} \cdot d \vec{\chi} + \sum_a 
   \E^{-2\rho- 2 \kappa_D  \vec{\alpha}^a \cdot \vec{\chi}} (f_a d
  \theta^a)^2 , \qquad f_a
  \equiv \frac{1}{\sqrt{2 \pi R}\, e_a}.
\end{equation}
To further simplify this, we define
\begin{equation}
\phi^I \equiv \left(\sqrt{\frac{d - 1}{d - 2}}  \frac{\rho}{\kappa_d}, \sqrt{2 \pi R} \,\chi^i\right) \,, \qquad \alpha^a_I \equiv \left( \sqrt{\frac{d - 2}{d - 1}}, \vec{\alpha}^a \right) \,,
\end{equation}
in terms of which the metric simplifies to
\begin{equation}
  d s^2 = \sum_{I=0}^{n_s} (d\phi^I)^2 + \sum_{a=1}^{n_v} \E^{- 2
  \kappa_d \alpha^a_I \phi^I}  (f_a d \theta^a)^2 \,.
\end{equation}
The $(n_s+1)$-dimensional vectors $\alpha_I^a$ satisfy
\begin{equation}
  \delta^{I J} \alpha_I^a \alpha_J^b = \gamma_a^{- 1} \delta_{a b} .
\end{equation}
Thus, after a change of basis for the scalars $\phi^I$ we obtain $\alpha_I^a =
\gamma_a^{- 1 / 2} \delta_I^a$, and the geometry factors:
\begin{equation}
  d s^2 = (d \phi^0)^2 + \sum_{a=1}^{n_v} \left[(d \phi^a)^2 + \E^{- 2
  \tilde{\alpha}_a \phi^a}  (f_a d \theta^a)^2\right]\,, \qquad \tilde{\alpha}_a
  \equiv \frac{\kappa_d}{\sqrt{\gamma_a}} \,.
\end{equation}
Here we have assumed $\vec{\beta} \ne \vec{0}$, so that $n_s = n_v$ and there is a scalar $\phi^0$ that does not couple to any of the axions. If instead $\vec{\beta} = \vec{0}$ then $n_s = n_v-1$ and this extra scalar is absent.

To disentangle the radion in this new basis, we note that
\begin{equation}
\rho = \frac{d-2}{d-1} \kappa_d\, n_I \phi^I \,, \qquad \text{where $n_I \equiv \left(\sqrt{\frac{d-1}{d-2}},0\right)$ in the original basis.}
\end{equation}
This gives $n^I \alpha_I^a = 1$ and $n^I n_I = \frac{d-1}{d-2}$, so in the new basis
\begin{equation}
n_I = \left(\sqrt{\frac{d-1}{d-2}-\sum_a \gamma_a}\,, \sqrt{\gamma_1}, \ldots, \sqrt{\gamma_{n_v}} \right) \,.
\end{equation}
Thus, the radion is a combination of the fields $\phi^a$ in each factor together with $\phi^0$, where the latter component goes to zero when $\vec{\beta} = \vec{0}$.

We now consider the complexified moduli space with imaginary axions $\theta^a
= - \iu \vartheta^a$. The distance function~\eqref{eq:D} becomes
\begin{equation}
\mathcal{D}_\pm = \sum_{a=1}^{n_v} \left(\frac{|q_a|}{\tilde{\alpha}_a f_a}\, \E^{\tilde{\alpha}_a \phi^a} \pm q_a \vartheta^a \right) \,. \label{eqn:genEMDdistfunc}
\end{equation}
To see how this behaves across the complexified moduli space, we first express the latter in terms of the more convenient variables
\begin{equation}
  Z_a \equiv \exp [\tilde{\alpha}_a \phi^a], \qquad T_a \equiv
  \tilde{\alpha}_a f_a \vartheta_a, \qquad L_a \equiv
  \frac{1}{\tilde{\alpha}_a},
\end{equation}
as in~\S\ref{subsec:AdS2}. In terms of these variables, the complexified moduli space metric becomes:
\begin{equation}
  d s^2 = (d \phi^0)^2 + \sum_a L_a^2\,  \frac{d Z_a^2 - d
  T_a^2}{Z_a^2} .
\end{equation}
Thus, we get $n_v$ copies of AdS$_2$ (each with an \emph{a priori} different radius) plus a decoupled $\mathbb{R}$ direction, where the latter is absent in the special case $\vec{\beta}=\vec{0}$).

The distance function~\eqref{eqn:genEMDdistfunc} is now:
\begin{equation}
\mathcal{D}_\pm = \sum_{a=1}^{n_v} \frac{L_a}{f_a}\,\left(|q_a| Z_a \pm q_a T_a \right) \,.
\end{equation}
Taking only one of the $q$'s to be non-vanishing, we see that there are extremality horizons at $T_a = \pm Z_a$ for each AdS$_2$ factor. These intersect along higher-codimension horizons where instantons with multiple non-zero $q$'s have vanishing action.

To locate the decompactification horizon, we note that:
\begin{equation}
\E^\rho = \E^{\frac{d-2}{d-1}\kappa_d n_I \phi^I} = \E^{\frac{d-2}{d-1}\kappa_d \sqrt{\frac{d-1}{d-2}-\sum_a \gamma_a} \phi^0} \prod_a Z_a^{\frac{d-2}{d-1} \gamma_a} \,.
\end{equation}
Thus, fixing $\phi^0$ for simplicity, the theory decompactifies when $Z_a \to \infty$ for any AdS$_2$ factor. Therefore as before the Poincar\'e horizon of each AdS$_2$ factor is a decompactification horizon. This restricts us to the causal diamond of the real moduli space separately in each AdS$_2$ factor

Finally, let us comment on the relationship to the IBD, generalizing~\S\ref{subsec:IDB}. Per~\eqref{eqn:genEMDgammacons}, the AdS$_2$ radii satisfy:
\begin{equation}
  \sum_a L_a^2 = \frac{1}{\kappa_d^2} \sum_a \gamma_a \leqslant
  \frac{1}{\kappa_d^2}  \frac{d - 1}{d - 2},
\end{equation}
where the inequality is saturated iff $\vec{\beta} = \vec{0}$. The longest timelike geodesic in each factor has length $\pi L_a$.
Since the metric factors, distances add quadratically and therefore the
longest timelike geodesic\footnote{Such a geodesic doesn't have to decompose
into timelike geodesics in each factor. Rather, some of its constituents could
be null or spacelike. However, this will only make the timelike length of the
geodesic in the total space shorter.} in the total space has length
\begin{equation}
  \sqrt{\sum_a (\pi L_a)^2} \leqslant D_{\ast} = \frac{\pi}{\kappa_d} 
  \sqrt{\frac{d - 1}{d - 2}} .
\end{equation}
Here we see the same critical distance showing up once again. Thus, as before the IDB is satisfied (marginally in some cases) even before we account for the extremality horizons.

\section{Discussion}
\label{sec:discussion}

In this paper, we have shown that extremal instanton solutions may be calculated by gradient flow; that in a dimensionally reduced theory, the action of an extremal instanton matches the wrapped worldline of an extremal black hole; and that the lower-dimensional extremal black hole masses and extremal instanton actions go to zero at the same locus in complexified field space, the extremality horizon. These technical results bolster a conceptual claim: there are physical boundaries of the complexified field space in quantum gravity, of which the extremality horizon is one, where local quantum field theory breaks down in characteristic ways. The vanishing of the mass of an entire tower of black hole states of different charges at the extremality horizon echoes the expected Distance Conjecture behavior where an infinite tower of states becomes massless at the {\em real} boundaries of field space. Because the extremality horizon is ruled by null geodesics that end at the infinite-distance boundaries of the real field space, this suggests that the characteristic breakdown of local QFT at the boundaries of the real field space will have a continuation along such null directions in complexified field space, to points that lie at a finite timelike distance in moduli space from the interior of the real slice.

We have focused on the dimensional reduction to $d = D-1$ dimensions of a $D$-dimensional theory of ordinary U(1) gauge fields. Our results on extremal instantons hold for any $D \geq 4$. This analysis straightforwardly extends to higher $p$-form gauge fields in $D \geq p + 3$ dimensions, by compactifying on a $p$-dimensional torus to $d = D - p$ dimensions. It would be interesting to study the case $D = p + 2$ (i.e., $d = 2$) in more detail. The ansatz~\eqref{eq:circlemetric} that we have used to go to Einstein frame fails there, so this case requires a separate analysis. 

An important future direction is to further pursue the connection of our work to the Weak Gravity Conjecture. The vanishing action of a tower of extremal instantons implies that semiclassical calculations, for instance of the $d$-dimensional axion potential $V(\theta)$, break down severely at the extremality horizon. If the Weak Gravity Conjecture is true, superextremal particles exist, which invalidate the semiclassical calculation before the extremality horizon is reached. Superextremal particles lead to a singularity in the $d$-dimensional complexified field space, but a mild one, where a single particle becomes massless (and then tachyonic, on the far side). It is tempting to view this as a motivation for the Weak Gravity Conjecture, along similar lines to recent discussions of axion wormholes and the imaginary distance bound in~\cite{DiUbaldo:2026rly, Maldacena:2026jqd} (see also related work~\cite{Begines:2026mlv, Etheredge:2026rio,Licciardello:2026roi,Hattab:2026ief,Kehagias:2026hca,Chandra:2026ynq,Apruzzi:2026hll}). A more detailed semiclassical calculation of the effects of extremal instantons, including the 1-loop functional determinant, would shed light on the nature of the singularity in $V(\theta)$ arising at $\vartheta_*$.

At the same time, the masslessness of the tower of extremal black holes at $\vartheta_*$ already implies a complete breakdown of local quantum field theory. In UV complete examples that we have assessed, this is related to a tower of particles (not just black holes) becoming massless, or strings or branes becoming tensionless, at the same location. It is then natural to complexify the Distance Conjecture, predicting that an infinite tower of states becomes massless along null geodesics in complexified field space that terminate at infinite-distance points of the real field space. When the timelike directions arise from complexified axions, this is necessarily a tower of states that has an axion-dependent mass. In this way, the complexified Distance Conjecture can provide more constraints on the nature of the tower than the original Distance Conjecture.

A great deal of attention in quantum gravity has focused on wormholes, from early work (e.g.,~\cite{Giddings:1987cg, Giddings:1988cx, Lee:1988ge, Abbott:1989jw, Coleman:1989zu}) to more modern developments aimed at a better understanding of holography and the black hole information problem (e.g.,~\cite{Maldacena:2004rf, Arkani-Hamed:2007cpn, Gao:2016bin, Saad:2018bqo, Almheiri:2019qdq, Penington:2019kki, Marolf:2020xie}). Our results suggest that extremal instantons may also provide a useful theoretical tool for probing the structure of quantum gravity theories. Since the Weak Gravity Conjecture is framed in terms of extremality, it should be no surprise that it has a close connection to extremal instantons.

A longstanding question about quantum gravity is which semiclassical saddles in complexified field space are relevant for gravitational path integrals. This has been a subject of intense investigation over many years~\cite{Gibbons:1978ac}. Among other applications, this question is important for understanding candidate wave functions of the universe in quantum cosmology~\cite{Hartle:1983ai,Halliwell:1989dy}. An important recent development is the KSW criterion~\cite{Kontsevich:2021dmb, Witten:2021nzp} (further investigated in, e.g.,~\cite{Lehners:2021mah, BenettiGenolini:2025jwe,Caminiti:2026efx}), which in some cases coincides with the imaginary distance bound~\cite{Maldacena:2026jqd}. 

It is in this context of complex saddles in gravitational path integrals that we find our most intriguing result. The extremality horizon, where extremal black holes become massless and extremal instantons have zero action, is localized to a null boundary of the complexified field space. In the example we studied in Sec.~\ref{subsec:AdS2}, the Poincar\'e horizon is a different null boundary, associated with decompactification. The region of field space in which local quantum field theory makes sense is (at most) a causal diamond enclosed by these null boundaries. This is very suggestive. In a general theory in which we analytically continue multiple axions, the field space can have a mixed-signature metric with more than one timelike direction, so the notion of causality breaks down. The appropriate setting for the general case is a fully complexified field space with a holomorphic metric. We anticipate that local quantum field theory must break down at or before surfaces in such complexified field space that are swept out by null geodesics ending on infinite-distance boundaries of the real field space. This is true in the string theory examples discussed in \S\ref{subsec:TypeIIB} and \S\ref{subsec:TypeIIA}. Further study of the boundaries of such complexified field spaces is highly motivated as a diagnostic for the validity of complex saddles in gravitational path integrals.

\section*{Acknowledgments}

We are grateful for conversations with Jordan Cotler, Gabriele Di Ubaldo, Dieter L\"ust, Jake McNamara, Cynthia Yan, and Matteo Zatti. BH is supported by NSF grant PHY-2412570. MR is supported in part by the DOE Grant DE-SC0013607. The work of TR was supported in part by STFC through grant UKRI4226 and by the Royal Society through grant RGS/R2/252603. This work was performed in part at the Aspen Center for Physics, which is supported by National Science Foundation grant PHY-2210452.

\appendix

\section{Generalized Einstein-Maxwell-dilaton gravity} \label{app:genEMD}

In this appendix, we give further details of the generalized Einstein-Maxwell-dilaton theory discussed in~\S\ref{subsec:genEMD} and~\S\ref{subsec:genEMDmoduligeometry}. We start with the action \eqref{eqn:SgenEMD} with no assumptions on $n_v$, $n_s$, or $\vec{\alpha}^a$. Since decoupled moduli have no effect on black hole solutions, we
assume that the $n_v$ vectors $\vec{\alpha}^a$ span
$\mathbb{R}^{n_s}$, and hence $n_s \leqslant n_v$. Generalizing~\eqref{eqn:EMDmassfunc} we then take the following ansatz for the extremal mass function:
\begin{equation}
  M (\vec{\chi}_{\infty}) = \sum_a \frac{\sqrt{\gamma_a} e_a | Q_a
  |}{\kappa_D} \E^{\kappa_D  \vec{\alpha}^a \cdot \vec{\chi}_{\infty}},
\end{equation}
for constants $\gamma_a$ to be determined. This leads to
\begin{equation}
  k_D M^2 +\mathfrak{g}^{i j} \partial_i M \partial_j M = \sum_{a, b} \left(
  \frac{D - 3}{D - 2} + \vec{\alpha}^a \cdot \vec{\alpha}^b \right) 
  \sqrt{\gamma_a \gamma_b} e_a e_b | Q_a Q_b | \E^{\kappa_D  (\vec{\alpha}^a +
  \vec{\alpha}^b) \cdot \vec{\chi}_{\infty}} .
\end{equation}
To simplify this, we require the term in parentheses to vanish when $a \ne b$, recovering the constraint~\eqref{eqn:alphacond}:
\begin{equation}
\vec{\alpha}^a \cdot \vec{\alpha}^b =  - \frac{D
  - 3}{D - 2}, \qquad (a \ne b). \label{eqn:alphacondApp}
\end{equation}
Since moreover
$t^{a b} Q_a Q_b = \sum_a e_a^2 Q_a^2 \E^{2 \kappa_D  \vec{\alpha}^a \cdot
  \vec{\chi}_{\infty}}$,
we can then solve the zero-force condition globally by choosing
\begin{equation}
  \gamma_a = \left( | \vec{\alpha}^a |^2 + \frac{D - 3}{D - 2} \right)^{- 1} . \label{eqn:gammaGenEMDApp}
\end{equation}
Combining~\eqref{eqn:alphacondApp} and~\eqref{eqn:gammaGenEMDApp}, we obtain
\begin{equation}
  \vec{\alpha}^a \cdot \vec{\alpha}^b = \gamma_a^{- 1} \delta_{a b} - \frac{D
  - 3}{D - 2} .
\end{equation}
Up to a change of basis, this fixes the coupling vectors $\vec{\alpha}^a$ in terms of the scalar inverse-couplings $\gamma_a$. Let us define the vector
\begin{equation}
\vec\beta \equiv \sum_a \gamma_a \vec{\alpha}^a \,.
\end{equation}
The length-squared of this vector must be non-negative, which gives a constraint on the inverse couplings $\gamma_a$:
\begin{equation}
  0 \leqslant \left| \vec{\beta} \right|^2 = \sum_{a, b}
  \gamma_a \gamma_b  \left( \gamma_a^{- 1} \delta_{a b} - \frac{D - 3}{D - 2}
  \right) = \sum_a \gamma_a  \left[ 1 - \frac{D - 3}{D - 2}  \sum_b \gamma_b
  \right],
\end{equation}
so we conclude that
\begin{equation}
  \sum_a \gamma_a \leqslant \frac{D - 2}{D - 3}. \label{eqn:gammabound}
\end{equation}
This is related to the fact that at most one of the vector couplings $\vec{\alpha}^a$ can be made arbitrarily small consistent with~\eqref{eqn:alphacondApp}.

When the bound \eqref{eqn:gammabound} is saturated, the $\vec{\alpha}^a$
become linearly dependent, satisfying
\begin{equation}
  \vec{\beta} = \sum_a \gamma_a  \vec{\alpha}^a = 0 . \label{eqn:alphaReln}
\end{equation}
In fact, this is the only posssible linear relation between them, since taking
the dot product of $\vec{\alpha}^b$ with $\sum_a \lambda_a \vec{\alpha}^a = 0$
produces the constraints $\lambda_a \propto \gamma_a$ and $\sum_a \gamma_a =
\frac{D - 2}{D - 3}$. Thus, when \eqref{eqn:gammabound} is saturated a single
dilaton decouples and $n_{s} = n_{v} - 1$, whereas otherwise
$n_{s} = n_{v}$.

The case $\vec{\beta} \ne \vec{0}$ $(n_{s} = n_{v})$ is closely analogous to
Einstein-Maxwell-dilaton gravity, to which it reduces for $n_v = 1$. Since the
$\vec{\alpha}^a$ are linearly independent, they generate an
$n_{s}$-dimensional cone. For $\hat{n}$ inside the polar of this
cone, we have $\hat{n} \cdot \vec{\alpha}^a < 0$, \footnote{For instance, we
can pick $\hat{n} \propto - \sum_a \gamma_a \vec{\alpha}_a$.} and so $M
(\vec{\chi} + \hat{n} \psi) \rightarrow 0$ as $\psi \rightarrow \infty$ for
any such $\hat{n}$, and the mass function vanishes within some cone of
asymptotic limits, just like in the EMD case.

The case $\vec{\beta} = \vec{0}$ $(n_{s} = n_{v} - 1)$ is more analogous to that of
Einstein-Maxwell gravity, to which it reduces for $n_v = 1$. Due to the
relation \eqref{eqn:alphaReln}, the convex hull of the $\vec{\alpha}^a$
contains the origin and thus they generate all of
$\mathbb{R}^{n_{s}}$, imply that for any $\hat{n}$ there is some $a$
such that $\hat{n} \cdot \vec{\alpha}^a > 0$. Thus, when $Q_1, \ldots,
Q_{n_{v}}$ are all non-vanishing, the mass function $M (\vec{\chi})$
blows up in every asymptotic limit. It must therefore have one or more local
mimima (i.e., one or more attractor points). Such a minimum would be a
solution to the equation:
\begin{equation}
  \sum_a \sqrt{\gamma_a} e_a | Q_a | \E^{\kappa_D  \vec{\alpha}^a \cdot
  \vec{\chi}_{\text{h}}}  \vec{\alpha}^a = 0 .
\end{equation}
Since there is a unique linear relation between the $\vec{\alpha}^a$, we
conclude that:
\begin{equation}
  \sqrt{\gamma_a} e_a | Q_a | \E^{\kappa_D  \vec{\alpha}^a \cdot
  \vec{\chi}_{\text{h}}} =\mathcal{N} \gamma_a .
\end{equation}
To solve for $\mathcal{N}$, we raise this equation to the power $\frac{D -
3}{D - 2} \gamma_a$ and take the product over $a = 1, \ldots, n_{v}$
to obtain:
\begin{equation}
  \mathcal{N}= \prod_a  \left| \frac{e_a Q_a}{\sqrt{\gamma_a}}
  \right|^{\frac{D - 3}{D - 2} \gamma_a} \qquad \Rightarrow \qquad \E^{\kappa_D
  \vec{\alpha}^a \cdot \vec{\chi}_{\text{h}}} = \frac{\sqrt{\gamma_a}}{e_a |
  Q_a |}  \prod_b \left| \frac{e_b Q_b}{\sqrt{\gamma_b}} \right|^{\frac{D -
  3}{D - 2} \gamma_b} .
\end{equation}
This uniquely fixes the location of the attractor point to be:
\begin{equation}
\vec{\chi}_h = \frac{1}{\kappa_D} \sum_a \gamma_a \log \left| \frac{\sqrt{\gamma_a}}{e_a Q_a}\right|\vec{\alpha}^a .
\end{equation}
The horizon area is determined by the charge function evaluated at the
attractor point
\begin{equation}
  A_h = V_{D - 2}  \left[ \frac{\sqrt{k_D}  | Q_h (\chi) |}{(D - 3) V_{D - 2}}
  \right]^{\frac{D - 2}{D - 3}} = V_{D - 2}  \prod_b \left| \frac{\kappa_D e_b
  Q_b}{(D - 3) V_{D - 2}  \sqrt{\gamma_b}} \right|^{\gamma_b} .
\end{equation}
As this is finite, the extremal $\vec{\beta}=\vec{0}$ black hole solutions have smooth horizons, unlike those for $\vec{\beta} \ne \vec{0}$, for which the horizon area goes to
zero in the extremal limit.

\bibliography{ref}
\bibliographystyle{utphys}

\end{document}